\documentclass[a4paper,fleqn]{cas-sc}

\usepackage{lineno,url}
\usepackage{amsmath,amssymb,amsthm}
\usepackage{bm}
\usepackage{graphicx}
\usepackage{booktabs}
\usepackage{multirow}
\usepackage{algorithm}
\usepackage[noend]{algpseudocode}
\usepackage{xcolor}
\usepackage{caption}
\usepackage{subcaption}
\usepackage{siunitx}
\usepackage{cleveref}
\usepackage{adjustbox}
\usepackage{float}
\usepackage[numbers,sort&compress]{natbib}
\newtheorem{proposition}{Proposition}
\begin{document}
\let\WriteBookmarks\relax
\def\floatpagepagefraction{1}
\def\textpagefraction{.008}

\shorttitle{Model-Free OSP as QUBO Problem}
\shortauthors{Tamuly et al.}
\title[mode=title]{ Model-Free OSP by Encoding Spectral Sensitivity and Modal Assurance Redundancy as a Quadratic Unconstrained Binary Optimisation Problem}

\author[1]{Pranjal Tamuly}[orcid=0000-0001-6511-5974]
\cormark[1]
\credit{Conceptualization, Methodology, Software, Validation,
        Formal analysis, Investigation, Data curation, Visualization,
        Writing~-- original draft, Writing~-- review \& editing}
\ead{pranjal.tamuly@unitus.it}

\author[2]{Enrique Garc\'{i}a-Mac\'{i}as}
\credit{Supervision, Investigation, Writing~-- original draft, Writing~-- review \& editing}
\ead{enriquegm@ugr.es}

\author[3]{Filippo Ubertini}
\credit{Supervision, Writing~-- original draft, Writing~-- review \& editing}
\ead{filippo.ubertini@unipg.it}

\author[1]{Stefano Ubertini}
\credit{Supervision, Writing~-- original draft, Writing~-- review \& editing}
\ead{stefano.ubertini@unitus.it}

\cortext[cor1]{Corresponding author}

\affiliation[1]{organization={Department of Economics, Engineering, Society
                              and Business Organisation, University of Tuscia},
    addressline={Via Santa Maria in Gradi, 4},
    city={Viterbo},
    postcode={01100},
    country={Italy}}

\affiliation[2]{organization={Department of Mechanics of Structures and Hydraulic Engineering, University of Granada},
    addressline={Campus Universitario de Fuentenueva, CP:18071},
    city={Granada},
    country={Spain}}

\affiliation[3]{organization={Department of Civil and Environmental Engineering, University of Perugia},
    city={Perugia},
    postcode={06125},
    country={Italy}}

\begin{highlights}
\item QUBO encoding of spectral sensitivity and spectral redundancy for OSP is developed.
\item The proposed OSP approach requires no finite-element model or mode-shape extraction.
\item The proposed OSP accommodates non-synchronous measurements.
\item QUBO+SA matches the exhaustive optimum and attains the lowest cost on all benchmarks.
\item The proposed approach is validated on two numerical and one experimental case study.
\end{highlights}

\begin{abstract}
Optimal sensor placement (OSP) for structural health monitoring requires selecting a small subset of measurement locations from a large candidate pool, yielding a combinatorial task whose number of possible configurations grows exponentially with pool size. Many established methods rely on greedy, non-backtracking selection strategies that may converge to local optima and may require a calibrated finite-element model. To alleviate these limitations, this paper formulates OSP as a Quadratic Unconstrained Binary Optimisation (QUBO) problem encoding two complementary data-driven objectives into a single symmetric matrix: spectral sensitivity, quantified by the integrated Welch power spectral density, and spectral redundancy, measured via a Spectral Modal Assurance Criterion (SMAC). The resulting QUBO is solved by classical Simulated Annealing (SA) with swap-based cardinality enforcement. The framework is tested on a planar truss, a three-dimensional shear building, and experimental data from a grandstand testbed. The results show that the proposed QUBO+SA matches the exhaustive optimum on the two benchmarks where brute-force verification is feasible and attains the lowest QUBO cost among all competing methods on the shear building, where exhaustive search is intractable. Furthermore, the proposed formulation is successfully validated using non-synchronous roving measurements, relaxing the need for a fully simultaneous sensor acquisition array, which is often impractical in large-scale civil structures. Overall, the proposed framework eliminates the need for finite-element models and mode-shape extraction, offering a unified data-driven methodology for identifying high-quality sensor configurations across large candidate sensor pools.
\end{abstract}


\maketitle

\section{Introduction}
\label{sec:intro}

Structural health monitoring (SHM) has emerged as an essential approach
for assessing the condition and ensuring the long-term safety of civil
infrastructure~\cite{farrar2007}. By continuously monitoring a structure's responses, SHM systems can identify changes in behaviour that may signal compromised integrity, allowing for preventive maintenance and reducing the risk of unexpected service interruption or failure. A fundamental prerequisite for any such system is the strategic placement of sensors, as the quality and completeness of the information captured depend directly on the instrumented locations.

From a computational standpoint, OSP is a combinatorial optimisation
problem over a search space that grows exponentially with the number of
candidate locations. For example, for a structure with \( M = 100 \) candidate degrees of freedom (DOF) and an allowance of \( K = 10 \) sensors, the number of feasible subsets is \( \binom{100}{10} \approx 1.73 \times 10^{13} \), making exhaustive search computationally expensive.  The problem is further complicated by the non-convexity of typical objective functions for sensor placement, which can yield numerous locally optimal solutions, thereby hindering the identification of a globally optimal solution. This has led to several strategies, including greedy selection methods that add or remove sensors sequentially without revisiting previous choices, metaheuristic approaches that enable more comprehensive exploration of the solution space, and, more recently, data-driven methods that leverage neural networks to jointly optimise sensor layout and damage detection~\cite{mssp_shi2024}. The following subsection presents an overview of prior studies in this domain.

\subsection{Prior work}
The development of OSP practices, spanning fundamental theories and real-world infrastructure deployments, has been the subject of numerous detailed reviews and surveys~\cite{ref_10,ref_11,ref_18,ref_29,ref_33}. 
Implementations of robust OSP networks have demonstrated utility across structures varying from high-rise towers to large suspension bridges subjected to varying loads and damage scenarios~\cite{ref_14,ref_16,ref_19,ref_39}. Established methods for OSP can be broadly classified into the following five categories:

\paragraph{Fisher information methods.}
Fisher information provides a natural criterion for OSP by quantifying the amount of statistical information a given sensor configuration carries about the unknown modal parameters. The Effective Independence (EFI) method~\cite{kammer1991} operationalises this idea by maximising the determinant of the Fisher Information Matrix (FIM) formed from the modal matrix, thereby maximising the identifiability of modal parameters.
Greedy variants sequentially add or remove sensors based on the marginal FIM
contribution~\cite{kammer1992}. Recent extensions have generalised the EFI criterion to accommodate full error covariance structures~\cite{mssp_kim2024}, maximise damage detectability through Fisher-based statistical testing~\cite{mssp_mendler2022}, and accommodate strain measurements~\cite{LopezCuervo2026OMA}. These methods are computationally efficient but require a calibrated finite-element model (FEM) to obtain analytical mode shapes and are inherently suboptimal due to the greedy, non-backtracking nature of the selection procedure.

\paragraph{OMA-based data-driven methods.}
A practically important class of methods bypasses the FEM by extracting the mode
shapes directly from ambient-vibration measurements through Operational Modal
Analysis (OMA) and using them as input to standard FIM-based placement criteria, such as EFI (see e.g.~\cite{pachon2020evaluation}). Frequency Domain Decomposition (FDD)~\cite{brincker2001} estimates mode shapes as the first left singular vector of the averaged cross-power spectral density matrix. In contrast, Stochastic Subspace Identification (SSI)~\cite{vanoverschee1996} extracts mode shapes from a block-Toeplitz correlation matrix via truncated singular value decomposition, offering greater robustness for closely spaced modes and noisy data~\cite{peeters1999}. Despite eliminating the FEM requirement, FDD+EFI shares two fundamental limitations inherited from the underlying EFI algorithm: (i)~they rely on an intermediate mode shape extraction step that introduces its own estimation errors ~\cite{mssp_bagirgan2023}, and (ii)~the subsequent sensor selection remains greedy and does not explore the combinatorial space globally.

\paragraph{Entropy, Information-theoretic, and Value-of-Information (VoI) methods.}
Papadimitriou~\cite{papadimitriou2004} formulated OSP as the minimisation of the
information entropy of the posterior distribution of structural parameters, which is then optimised through a heuristic discrete search that becomes expensive for large candidate pools. Since then, Bayesian optimal sensor placement and mutual-information maximisation have been extensively explored, aiming to maximise spatial information gain and reduce estimation uncertainties~\cite{ref_12,ref_26,ref_28,ref_37,ref_38}, with recent formulations employing Bayes risk~\cite{mssp_yang2022} and two-stage Bayesian model updating~\cite{mssp_bansal2022} as design objectives. Information-theoretic utility functions have also been extended to virtual-sensing applications using augmented Kalman filtering~\cite{mssp_ercan2023} and to offshore wind turbines where sensor installation cost is explicitly incorporated~\cite{mssp_maes2022}. Additionally, recent expansions incorporate operational failure risks and the VoI directly into the placement framework, attempting to quantify the economic value of deploying sensor nodes for life-cycle management~\cite{ref_1,ref_7,ref_22,ref_36}. However, these approaches require expensive probabilistic model evaluations that scale poorly with the candidate set size, and their search strategies remain greedy or sequential, offering little guarantee of global optimality.

\paragraph{Metaheuristic methods.}
To overcome the limitations of these greedy and sequential heuristic strategies, population-based metaheuristics have been applied to OSP as global search tools. Genetic algorithms~\cite{liu2008}, particle swarm optimisation~\cite{ref_27}, adaptive monkey algorithms~\cite{ref_5}, and hybrid discrete firefly algorithms~\cite{ref_15} have been used to escape local minima in the combinatorial landscape. Non-probabilistic multi-objective formulations have further extended this class of methods by combining load-dependent criteria with interval uncertainty quantification~\cite{mssp_yangxia2022}. Although they avoid the pitfalls of simple greedy selections, their computational cost scales poorly with the number of candidate locations, frequently relying on repeated evaluations of complex objective functions \cite{ref_18}.

\paragraph{Combinatorial approaches.}
A recent line of work casts sensor placement directly as a Quadratic Unconstrained Binary Optimization (QUBO) problem, leveraging its natural binary decision structure for combinatorial search. In a related data-driven direction, Inoue et~al.~\cite{mssp_inoue2023} formulated sensor selection as a maximum-clique problem and solved it on a digital annealing machine, demonstrating the viability of annealing-based solvers for high-dimensional placement tasks. San Mart\'{i}n and L\'{o}pez Droguett~\cite{sanmartin2023} introduced a QUBO model for sensor placement in SHM based on modal strain energy (MSE), encoding the sensitivity of each candidate location as the fraction of total strain energy captured by that sensor for each retained mode. The resulting QUBO was solved with classical simulated annealing and tested on Warren truss bridges of varying scale, with approximation ratios reported relative to exhaustive search. While that contribution demonstrated that QUBO is a viable and powerful problem representation for OSP, the MSE objective still requires the full set of mass-normalised mode shapes and the corresponding stiffness matrix from a calibrated FEM. In the absence of a validated FEM, which is a common situation for ageing infrastructure, non-standard geometries, or structures undergoing progressive deterioration, these methods may not be readily applied.

In summary, the existing body of work reveals several recurring gaps. Greedy and FIM-based methods select sensors sequentially without revisiting earlier decisions, which may confine them to local optima and offer little guarantee of global optimality. OMA-based approaches avoid the need for a FEM but introduce an intermediate mode shape extraction step whose errors can propagate directly into the placement. Entropy and Bayesian formulations provide a principled probabilistic framework, yet their computational cost grows rapidly with the number of candidate locations,
limiting scalability. Existing QUBO formulations showed promising results, yet they remain dependent on a calibrated FEM for their modal strain energy objective.  Finally, explicit control over inter-sensor redundancy has received comparatively little attention, with most criteria
addressing it only indirectly, not as a tunable design parameter.

\subsection{Contributions of this paper}

The present work addresses these gaps through a fully data-driven QUBO formulation for OSP that operates entirely on healthy-state ambient vibration records, requiring neither a calibrated FEM nor mode shape extraction. Two physically complementary objectives, namely spectral sensitivity and spectral redundancy, are encoded into a single symmetric QUBO matrix whose diagonal entries reward informative sensor locations and whose off-diagonal entries penalise the co-selection of spectrally similar pairs. The sensitivity of each candidate location is quantified by the integrated Welch power spectral density of its acceleration record, while the pairwise redundancy is measured through a Spectral Modal Assurance Criterion (SMAC), obtained from the normalised FFT magnitude spectra.

The power spectral density and the Modal Assurance Criterion are individually well-established tools in structural dynamics; the present contribution adapts these concepts specifically to the OSP problem. First, the integrated Welch PSD is employed directly as a scalar placement objective, whereas existing OMA-based workflows typically treat it only as an intermediate quantity for subsequent mode-shape extraction. Second, the SMAC is evaluated using normalised FFT magnitude spectra associated with individual candidate locations, in place of extracted mode-shape vectors, thereby bypassing the modal identification stage. Third, these two quantities are jointly incorporated into the diagonal and off-diagonal terms of a symmetric QUBO matrix, recasting sensor selection as a binary combinatorial optimization problem suitable for global search, in contrast to the sequential heuristic evaluation characteristic of greedy algorithms. A further practical consequence of this formulation is its natural compatibility with non-synchronous sensor measurements. Both the integrated PSD and the normalised FFT spectrum are computed independently at each candidate location, so simultaneous multi-channel recording is not required. The framework, therefore, directly accommodates roving sensor setups in which a limited number of sensors are repositioned across successive measurement stages, where deploying a full simultaneous array is economically or logistically infeasible. Finally, the resulting QUBO is solved by classical Simulated Annealing (SA)~\cite{kirkpatrick1983} with swap-based cardinality enforcement, whose probabilistic acceptance criterion enables escape from the local minima that confine greedy strategies while scaling efficiently to large candidate pools. All things considered, this paper makes the following original contributions:

\begin{enumerate}

  \item \textbf{The Spectral Modal Assurance Criterion (SMAC).}
        The classical Modal Assurance Criterion is generalised by
        applying its formula directly to the normalised FFT magnitude
        spectra of individual acceleration records. This removes the
        modal-identification stage that has so far linked MAC-based
        redundancy criteria to a calibrated structural model.

  \item \textbf{A model-free QUBO encoding of optimal sensor placement.}
        The integrated Welch power spectral density (sensitivity
        reward) and SMAC (quadratic redundancy penalty) are placed on
        the diagonal and off-diagonal entries of a single symmetric
        matrix, mapping the $K$-sensor selection problem to
        the canonical QUBO form.

  \item \textbf{Penalty-free cardinality enforcement.}
        The $K$-sensor budget is imposed structurally by the swap moves of the SA solver, which exchange one selected sensor for one unselected sensor and thereby keep every visited state feasible. This structurally eliminates the associated penalty weight, whose tuning is a notorious difficulty in QUBO formulations, leaving only the two physical sensitivity and redundancy objectives in the cost function.

  \item \textbf{Native compatibility with non-synchronous, roving
        sensor deployments.} Both the integrated Welch PSD and the normalised FFT spectrum are computed independently at each candidate location, so the assembly of the QUBO matrix does not require fully simultaneous multi-channel acquisition. The formulation therefore supports roving-sensor campaigns in which a limited number of sensors are repositioned across the candidate sensor pool. This eliminates a practical constraint that limits many existing OSP pipelines for large-scale civil structures.
\end{enumerate}

The remainder of this paper is organised as follows. \Cref{sec:method} develops the proposed methodology, presenting the spectral sensitivity and SMAC redundancy objectives, the QUBO matrix assembly, and the Simulated Annealing solver. \Cref{sec:framework} describes the investigation framework, including the selection of comparison methods, performance metrics, and experimental design. \Cref{sec:numerical1,sec:numerical2,sec:numerical3} report results and discussion for three case studies of increasing complexity: a planar Warren truss, a three-dimensional shear building, and experimental validation on the Qatar University Grandstand. \Cref{sec:conclusions} draws conclusions and outlines directions for future work.

\section{Methodology}
\label{sec:method}

The optimal sensor placement identifies the subset of $K$ locations, from a set of $M$ candidates, that maximises the structural observability of the monitoring network~\cite{ostachowicz2019}. However, OSP must strike a critical balance, as too few sensors may provide insufficient structural information, while too many can be economically impractical. More importantly, a poorly designed spatial arrangement of sensors can render the monitoring system ineffective regardless of the total number of sensors installed, making OSP a key engineering decision for the reliability and cost-effectiveness of any SHM deployment.

Achieving this balance requires placement strategies that remain effective under realistic monitoring constraints. The preceding review identified three recurring limitations of existing OSP methods: greedy, non-backtracking search strategies; dependence on a calibrated FEM or mode shape extraction; and the absence of explicit redundancy control. These limitations motivate the design of a framework that (i)~derives its objectives entirely from measured vibration data, (ii)~encodes both sensitivity and redundancy in a single mathematical object, and (iii)~solves the resulting combinatorial problem through a global search strategy.

\begin{figure}[t]
  \centering
  \includegraphics[width=\textwidth]{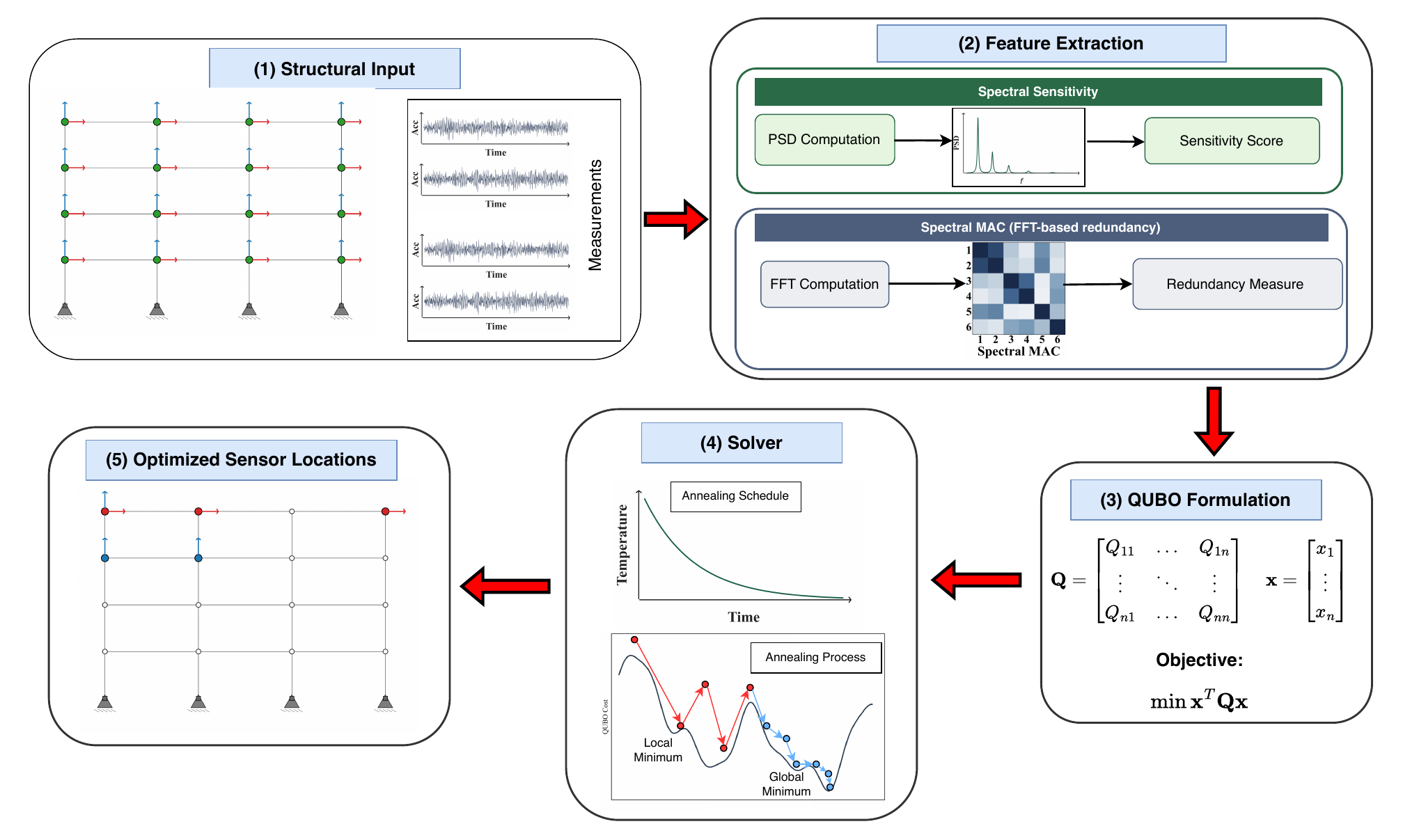}
  \caption{Overview of the proposed QUBO+SA framework.}
  \label{fig:pipeline}
\end{figure}

The proposed methodology (\Cref{fig:pipeline}) begins by collecting ambient-vibration response data at all candidate locations in the sensor pool (1). Then, a scalar \emph{spectral sensitivity} score for each candidate sensor location is derived from the Welch power spectral density of the raw acceleration records as a local measure of vibration intensity within the structural frequency band (2). Pairwise \emph{SMAC redundancy} values are then obtained by evaluating the Spectral Modal Assurance Criterion directly on the normalised FFT magnitude spectra, providing an explicit measure of  similarity between any two candidate locations respond to ambient excitation. These two quantities are assembled into a single symmetric Quadratic Unconstrained Binary Optimisation (QUBO) matrix $\bm{Q} \in \mathbb{R}^{M \times M}$ (3) whose minimisation over binary vectors yields the optimal sensor subset. The QUBO is solved by SA (4), whose probabilistic acceptance rule enables it to escape local minima that trap greedy algorithms. The cardinality constraint, which defines the number of sensors to be selected, is not embedded in the cost function but is instead enforced structurally. The SA solver uses swap moves that exchange one selected sensor with one unselected sensor at every iteration, guaranteeing that every candidate solution satisfies the sensor budget by construction. Neither a FEM nor mode shape extraction is required at any point in the framework.

\subsection{Spectral Sensitivity}
\label{sec:method:info}

The first stage of the framework assigns a scalar \emph{sensitivity score}
to every candidate sensor location, quantifying the strength of its
response to structural vibration.  The underlying principle is straightforward:
sensors positioned at or near the antinodes of the dominant structural modes
capture vibration energy efficiently and are therefore more informative for
health monitoring purposes, while sensors near modal nodes or in regions
dominated by measurement noise, contribute little structural information regardless of the number of samples collected.

The spectral content of each measurement is characterised using the
Welch power spectral density (PSD) estimate~\cite{welch1967}, which
averages periodograms computed from overlapping, windowed segments of
the time series to produce a statistically stable estimate of the
signal's power distribution across frequency.  Only the energy within
the structural frequency band $[f_{\min}, f_{\max}]$ is retained to avoid contamination due to ambient noise and electrical interference.  By integrating the PSD over
this band alone, the sensitivity score isolates the sensor's
structural sensitivity from its total signal power.

Formally, let $\bm{a}_i^{(s)} \in \mathbb{R}^{N_t}$ denote the acceleration time
series of $N_t$ samples recorded at candidate location $i$ during
independent measurement record $s$, where $s = 1,\ldots,N$ indexes the
available records and $i = 1,\ldots,M$ indexes the candidate sensor
locations.  The one-sided PSD of
each record is estimated via Welch's method~\cite{welch1967}:
\begin{equation}
  \hat{S}_i^{(s)}(f) =
    \mathrm{Welch}\!\left(\bm{a}_i^{(s)};\; f_s,\; n_{\rm seg}\right),
  \label{eq:welch}
\end{equation}
where $f_s$ is the sampling frequency and $n_{\rm seg}$ is the segment
length.  A Hann window with 50\% overlap is applied to each segment,
and the frequency resolution is $\Delta f = f_s / n_{\rm seg}$.
The structural frequency band $[f_{\min},\,f_{\max}]$ is a
user-specified range that brackets the resonances of interest.  In
practice, an approximate band is readily determined from engineering
judgement on the structure type or from visual
inspection of the raw PSD of any single channel.  
The raw sensitivity score is then defined as the average in-band power
across all $N$ samples:
\begin{equation}
  \tilde{I}_i = \frac{1}{N}\sum_{s=1}^{N}
                \int_{f_{\min}}^{f_{\max}} \hat{S}_i^{(s)}(f)\,\mathrm{d}f.
  \label{eq:info_raw}
\end{equation}
Averaging over multiple records reduces the effect of non-stationary ambient
excitation, producing a stable estimate of the mean structural response
energy at each location. The integrated in-band PSD is adopted as a deliberately model-free proxy for the measurement signal-to-noise ratio at each candidate location. Finally, since the absolute power level depends on the excitation amplitude and sensor sensitivity, both of which may vary
across installations, $\tilde{I}_i$ is mapped to the unit interval via min-max normalisation to make scores directly comparable across all candidates locations:
\begin{equation}
  I_i = \frac{\tilde{I}_i - \min_j \tilde{I}_j}
             {\max_j \tilde{I}_j - \min_j \tilde{I}_j}
        \in [0, 1].
  \label{eq:info_norm}
\end{equation}
A score of $I_i = 1$ identifies the most responsive candidate location in the network, while $I_i = 0$ identifies the least responsive.

\subsection{Spectral Modal Assurance Criterion (SMAC)}
\label{sec:method:mac}

The second stage quantifies the degree to which any two candidate sensor
locations provide redundant structural information.  Placing two sensors
that observe nearly identical structural responses adds no new
information and wastes the sensor budget. A principled redundancy
measure must therefore detect when two locations respond similarly
across the full range of operational conditions.

The Modal Assurance Criterion (MAC)~\cite{allemang2003}, originally developed to assess the correlation between experimentally identified mode-shape vectors, provides a natural basis for assessing sensor redundancy. However, its direct application requires the experimentally identified mode shapes and, therefore, a mode shape extraction step. Instead, the present work adopts a MAC-based variation, termed SMAC, evaluated directly on the \emph{raw FFT magnitude spectra} of the measured acceleration signals. On this basis, two sensors that are spatially close or exhibit similar responses across the dominant modes yield highly correlated spectral shapes and are therefore considered redundant.To suppress dependence on the forcing amplitude and sensor gain, the comparisons are made on the \emph{normalised} spectra. The FFT magnitude spectrum of sensor $i$ is first averaged across the $N$ available records and band-limited to the structural frequency range $[f_{\min}, f_{\max}]$ to
exclude out-of-band noise:

\begin{equation}
  \bar{\bm{Y}}_i =
    \frac{1}{N}\sum_{s=1}^{N}
    \bigl|\mathrm{FFT}(\bm{a}_i^{(s)})\bigr|_{[f_{\min},f_{\max}]}
    \in \mathbb{R}^{N_f},
  \label{eq:fft_band}
\end{equation}

\noindent where $N_f$ is the number of discrete frequency bins within the band. Averaging the magnitude spectra before comparison suppresses the per-record excitation realisation and yields a stable estimate of each sensor's characteristic spectral shape.  The averaged spectrum is then normalised to unit Euclidean length, so that subsequent comparisons reflect the \emph{shape} of the spectral response and not its magnitude:

\begin{equation}
  \hat{\bm{Y}}_i =
    \frac{\bar{\bm{Y}}_i}{\|\bar{\bm{Y}}_i\|_2}.
  \label{eq:fft_norm}
\end{equation}

The SMAC between sensors $i$ and $j$ is defined as the squared cosine similarity of their normalised averaged spectra. It has the same algebraic form as the classical mode-shape MAC, but is applied to frequency-domain spectral vectors instead of identified mode-shape vectors:

\begin{equation}
  R_{ij} =
    \left(\hat{\bm{Y}}_i \cdot \hat{\bm{Y}}_j\right)^2
    \in [0, 1].
  \label{eq:mac_matrix}
\end{equation}

Because $R_{ij}$ derives from each sensor's own record-averaged spectrum, it depends only on per-channel quantities and does not require synchronous acquisition. The resulting matrix $\bm{R} \in [0,1]^{M \times M}$ is symmetric ($R_{ij} = R_{ji}$) with unit diagonal ($R_{ii} = 1$) by construction. The algebraic derivation of \Cref{eq:mac_matrix} from the unit-normalised spectra is given in \Cref{app:mac_derivation}. A value of $R_{ij} \approx 1$ indicates that sensors $i$ and $j$ exhibit nearly identical spectral shapes on average, implying that they observe the same structural modes with the same relative amplitudes and that co-selecting both would be redundant. Conversely, $R_{ij} \approx 0$ indicates spectral orthogonality: the two sensors capture structurally complementary information and should both be retained if the budget allows. The off-diagonal entries of $\bm{R}$ thus provide a direct, data-driven map of spatial redundancy across the candidate network, without requiring any mode shape identification or FEM. Note that, because SMAC is constructed from FFT magnitude spectra, it deliberately discards inter-sensor phase information. It therefore quantifies redundancy in spectral-amplitude patterns rather than the signed or complex correlation captured by the classical mode-shape MAC. For further details, The link between the SMAC defined above and the classical mode-shape MAC is formalised by the proposition and proof in \Cref{app:fft_mac}.

A practical consequence of defining both $I_i$ and $R_{ij}$ solely on spectral magnitudes is the relaxation of strict temporal synchronisation requirements of the recorded measurements. This permits the QUBO matrix to be assembled from successive roving deployments, substantially reducing the experimental overhead for large candidate pools.

\subsection{QUBO Formulation}
\label{sec:method:qubo}

Given the spectral sensitivity scores $I_i$ and the pairwise redundancy matrix $R_{ij}$, the sensor placement problem is cast as a Quadratic Unconstrained Binary Optimisation (QUBO)~\cite{kochenberger2014}.  The QUBO problem for OSP is defined by a single symmetric matrix $\bm{Q}$ and consists of minimising the quadratic form $\bm{x}^{\!\top}\bm{Q}\bm{x}$ over binary vectors $\bm{x} \in \{0,1\}^M$, where $M$ is the total number of candidate sensor locations, $x_i = 1$ indicates that sensor $i$ is selected, and $x_i = 0$ otherwise.Each candidate index $i$ corresponds to a uniaxial measurement channel at a single translational degree of freedom (DOF), and the budget $K$ refers to the number of uniaxial channels to be selected. Rather than introducing the cardinality constraint $\lambda\bigl(\sum_{i} x_i - K\bigr)^{2}$, the SA solver enforces $\|\bm{x}\|_0 = K$ through swap moves that maintain exactly $K$ selected sensors at every iteration (see \Cref{sec:method:sa}). Since every state visited by a $K$-conserving search satisfies $\sum_{i} x_i = K$, this cardinality penalty is identically zero on the feasible set and is invariant under the optimisation, leaving the minimisers of $H(\bm{x})$ unchanged. The cost function therefore contains only the two physical objectives:

\begin{equation}
  H(\bm{x}) =-\alpha
    \underbrace{ \sum_{i=1}^{M} I_i\, x_i}_{\text{(i) sensitivity}}
  + \beta\underbrace{ \sum_{i < j} R_{ij}\, x_i x_j}_{\text{(ii) SMAC redundancy}}.
  \label{eq:hamiltonian}
\end{equation}
Term~(i) is a linear reward, which accumulates the sensitivity score of
every selected sensor, so that minimising $H$ encourages the selection of
locations with high spectral response energy. The negative sign ensures
that selecting an informative sensor \emph{reduces} the cost. Term~(ii)
is a quadratic penalty on co-selected pairs that adds a cost proportional to
$R_{ij}$ whenever both sensors $i$ and $j$ are in the selected set, directly
penalising spatially redundant pairs. The penalty is applied only to pairs
($i < j$) to avoid double-counting. The non-negative weights $\alpha$ and
$\beta$ control the relative importance of sensitivity and redundancy,
respectively, and are the only user-specified parameters. The choice of the ratio $\alpha/\beta$  determines the character of the optimal placement.  Since the sensitivity scores $I_i \in [0,1]$ and the SMAC values $R_{ij} \in [0,1]$ are both normalised, the ratio $\alpha/\beta$ directly controls the transition between these regimes and can be selected in a principled, data-driven manner via Pareto front analysis, as described in \Cref{sec:numerical1}.

To cast $H(\bm{x})$ in standard QUBO form, the two terms are absorbed into
a symmetric matrix $\bm{Q} \in \mathbb{R}^{M \times M}$ such that
$H(\bm{x}) = \bm{x}^{\!\top}\bm{Q}\bm{x}$. Since the quadratic form
expands as
$\bm{x}^{\!\top}\bm{Q}\bm{x}
  = \sum_i Q_{ii}x_i + 2\sum_{i<j}Q_{ij}x_ix_j$
(using $x_i^2 = x_i$ for binary variables), matching coefficients with
\eqref{eq:hamiltonian} gives:
\begin{align}
  Q_{ii} &= -\alpha\, I_i, \label{eq:Q_diag} \\
  Q_{ij} &= \tfrac{1}{2}\,\beta\, R_{ij},
             \quad i \neq j. \label{eq:Q_offdiag}
\end{align}
The step-by-step derivation of \Cref{eq:Q_diag,eq:Q_offdiag} from
\Cref{eq:hamiltonian} is provided in \Cref{app:qubo_derivation}.
The diagonal entry $Q_{ii}$ rewards sensitivity (negative, lowering
cost for responsive locations) and the off-diagonal entry $Q_{ij}$ penalises
co-selection of spectrally similar sensors, with the penalty proportional
to their SMAC redundancy $R_{ij}$. The resulting matrix $\bm{Q}$ is
symmetric and constitutes a complete encoding of the placement objective
in standard QUBO form, ready to be passed to any compatible combinatorial
solver.

The contribution of the QUBO representation beyond a weighted
objective is worth stating explicitly. First, it compresses both objectives into a single symmetric matrix
that is solver-agnostic, so the same $\bm{Q}$ can be minimised by simulated
annealing, tabu search, or a quantum annealer without reformulation, decoupling
the placement objective from the choice of optimiser. Second, the quadratic
form weighs all pairwise redundancies of a candidate subset simultaneously
rather than one decision at a time, and it is this collective evaluation that
enables the swap-based annealer to recover the  global optimum  where sequential greedy heuristics may fail. The methodological contribution, therefore, lies not in
the solver, but in the model-free encoding: in contrast to existing QUBO
formulations of sensor placement, whose modal strain-energy objective is
derived from a calibrated FEM~\cite{sanmartin2023,mssp_inoue2023},
the present matrix is assembled entirely from measured response spectra.

\subsection{Simulated Annealing}
\label{sec:method:sa}

Once the QUBO matrix $\bm{Q}$ has been assembled, the sensor placement problem reduces to finding the binary vector $\bm{x}^* \in \{0,1\}^M$ with exactly $K$ ones that minimises $\bm{x}^{\!\top}\bm{Q}\bm{x}$.  The placement objective is non-convex with numerous local minima, and SA~\cite{kirkpatrick1983} is adopted as the solver because its probabilistic acceptance rule provides a principled mechanism for escaping such local minima.  The method draws on an analogy with the slow cooling of a physical material, in which the QUBO objective cost $H(\bm{x})$ defined in Eq.~\eqref{eq:hamiltonian} plays the role of the system energy~$E$, and the cost change associated with a candidate move from the current configuration $\bm{x}$ to a neighbouring configuration $\bm{x}'$ is denoted:

\begin{equation}
  \Delta E \;\triangleq\; H(\bm{x}') - H(\bm{x}).
  \label{eq:deltaE}
\end{equation}

\begin{figure}[t]
  \centering
  \includegraphics[width=0.7\textwidth]{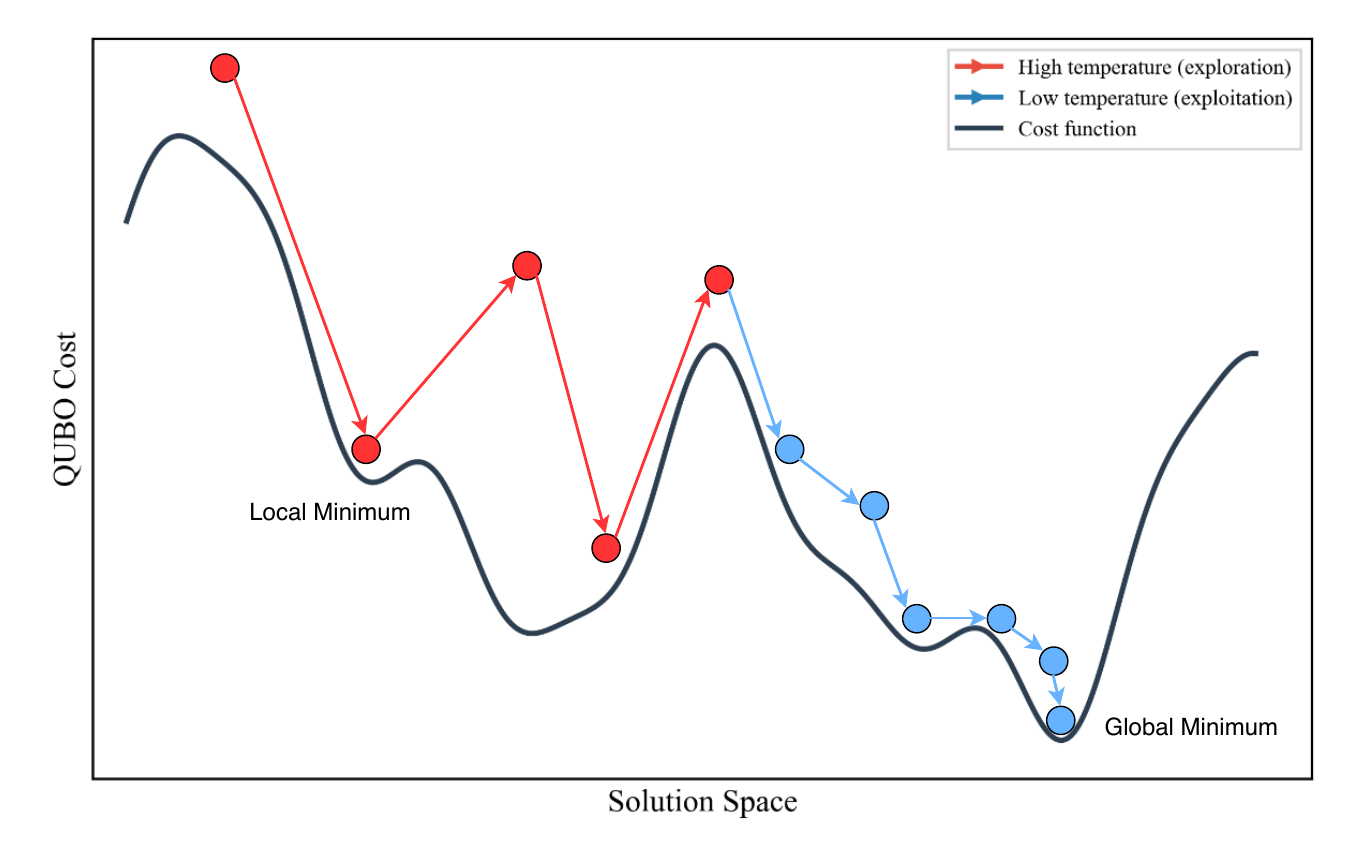}
  \caption{Illustrative representation of the Simulated Annealing
           exploration process.  The algorithm navigates a non-convex
           energy landscape by accepting cost-increasing moves with a
           temperature-dependent probability, enabling it to escape
           local minima and converge toward the global optimum.}
  \label{fig:sa_exploration}
\end{figure}

The search is controlled through a temperature parameter $T$ that decreases monotonically over the course of the optimisation. As illustrated in \Cref{fig:sa_exploration}, the behaviour of the
algorithm changes qualitatively as $T$ evolves. At high temperature the acceptance probability $\exp(-\Delta E / T)$ is close to unity even for large cost increases, so the search takes broad, exploratory steps across the landscape, readily crossing energy barriers between distant basins.
This early-stage behaviour is essential as it allows the algorithm to survey widely separated regions of the solution space and avoid committing prematurely to any single basin of attraction. As $T$ is reduced, progressively smaller cost increases are tolerated, so the search narrows and the accepted moves become increasingly local, concentrating around the most promising configurations discovered during the high-temperature phase. At sufficiently low temperatures, the algorithm behaves almost deterministically, accepting only cost-decreasing moves and refining the current best solution. This gradual transition from global exploration to local exploitation is the mechanism by which SA balances breadth and depth in its search, and the basis of its convergence to high-quality solutions on non-convex landscapes where greedy methods settle for the nearest local minimum. Importantly, each SA iteration evaluates only a single swap move, so the per-iteration
cost remains manageable for large candidate pools, where dense matrix factorisation methods become prohibitive.

Throughout the optimisation, the cardinality constraint
$\|\bm{x}\|_0 = K$ is enforced structurally by adopting a \emph{swap move}~\cite{aarts1989,glover1997tabu}. At each step, one selected sensor ($x_i = 1$) is
exchanged with one unselected sensor ($x_j = 0$), leaving the number of the selected sensors remains invariant.  This guarantees that every visited state is feasible,
eliminating the need for a cardinality penalty term in the cost function
and leaving only the two physical objectives encoded in
\eqref{eq:Q_diag}--\eqref{eq:Q_offdiag}.

The probability of accepting a proposed move depends on the change in QUBO
cost $\Delta E$:
\begin{equation}
  P \, (\text{accept}) =
    \begin{cases}
      1 & \text{if } \Delta E < 0, \\
      \exp(-\Delta E / T) & \text{if } \Delta E \geq 0,
    \end{cases}
  \label{eq:metropolis_sa}
\end{equation}
where $T$ is annealed from an initial value $T_i$ to a final value $T_f$
over $N_{\rm iter}$ iterations using an exponential cooling schedule
$T_t = T_i (T_f / T_i)^{t/N_{\rm iter}}$.  The algorithm is restarted
$N_{\rm restart}$ times from independent random $K$-subsets to reduce
sensitivity to the initial configuration.  The complete implementation of the proposed Quadratic Unconstrained Binary Optimisation with simulated Annealing (QUBO+SA) is summarised in \Cref{alg:pipeline}.

\begin{algorithm}[t]
\caption{Pseudo code for proposed QUBO+SA framework.}
\label{alg:pipeline}
\begin{algorithmic}[1]
\Require Acceleration records $\{\bm{a}_i^{(s)}\}$,\;
         $K$,\; $\alpha,\beta$,\;
         $T_i,\; T_f,\; N_{\rm iter},\; N_{\rm restart}$
\Ensure $\bm{x}^*$: binary vector with exactly $K$ ones
\Statex
\Statex \textbf{Stage 1: Spectral sensitivity}
\For{each candidate location $i = 1,\ldots,M$}
  \State $\hat{S}_i^{(s)}(f) \leftarrow
    \mathrm{Welch}\!\bigl(\bm{a}_i^{(s)};\; f_s,\; n_{\rm seg}\bigr)$
    \quad $\forall\, s$
  \State $\tilde{I}_i \leftarrow \frac{1}{N}\sum_{s}
    \int_{f_{\min}}^{f_{\max}} \hat{S}_i^{(s)}(f)\,\mathrm{d}f$
\EndFor
\State $I_i \leftarrow (\tilde{I}_i - \min_j \tilde{I}_j)\,/\,
  (\max_j \tilde{I}_j - \min_j \tilde{I}_j)$
  \quad $\forall\, i$
  \Comment{Min-max normalisation}
\Statex
\Statex \textbf{Stage 2: SMAC redundancy}
\For{each candidate location $i = 1,\ldots,M$}
  \State $\bar{\bm{Y}}_i \leftarrow
    \frac{1}{N}\sum_{s}\bigl|\mathrm{FFT}(\bm{a}_i^{(s)})\bigr|_{[f_{\min},f_{\max}]}$,\;
    $\hat{\bm{Y}}_i \leftarrow \bar{\bm{Y}}_i / \|\bar{\bm{Y}}_i\|_2$
\EndFor
\For{each pair $(i,j)$ with $i < j$}
  \State $R_{ij} \leftarrow
    \bigl(\hat{\bm{Y}}_i \cdot \hat{\bm{Y}}_j\bigr)^2$
\EndFor
\Statex
\Statex \textbf{Stage 3: QUBO matrix assembly}
\For{$i = 1,\ldots,M$}
  \State $Q_{ii} \leftarrow -\alpha\, I_i$
  \For{$j = i+1,\ldots,M$}
    \State $Q_{ij} \leftarrow \tfrac{1}{2}\,\beta\, R_{ij}$;\;
           $Q_{ji} \leftarrow Q_{ij}$
  \EndFor
\EndFor
\Statex
\Statex \textbf{Stage 4: Simulated Annealing}
  \Comment{Cardinality $\|\bm{x}\|_0 = K$ enforced by swap moves below}
\For{$l = 1$ to $N_{\rm restart}$}
  \State Initialise $\bm{x} \leftarrow$ random $K$-subset
  \For{$t = 1$ to $N_{\rm iter}$}
    \State $T \leftarrow T_i \cdot (T_f / T_i)^{t/N_{\rm iter}}$
           \Comment{Exponential cooling}
    \State Sample $i \in \{k : x_k = 1\}$,\;
           $j \in \{k : x_k = 0\}$ uniformly at random
    \State $\bm{x}' \leftarrow \bm{x}$ with $x_i \leftarrow 0$,\;
           $x_j \leftarrow 1$
           \Comment{Swap move; $\|\bm{x}'\|_0 = K$}
    \State $\Delta E \leftarrow
           \bm{x}'^{\!\top}\bm{Q}\bm{x}' -
           \bm{x}^{\!\top}\bm{Q}\bm{x}$
    \If{$\Delta E < 0$ \textbf{or}
        $u \sim \mathcal{U}(0,1) < \exp(-\Delta E / T)$}
      \State $\bm{x} \leftarrow \bm{x}'$
    \EndIf
  \EndFor
\EndFor
\State \Return best $\bm{x}$ across all restarts
\end{algorithmic}
\end{algorithm}

\section{Investigation Framework}
\label{sec:framework}

To assess the performance and practical applicability of the proposed QUBO+SA approach, five benchmark methods are included in the comparative study:

\begin{itemize}
  \item \textbf{Random placement.} A single set of $K$ sensors is drawn uniformly at random without replacement from the candidate pool, using a fixed random seed for reproducibility. This non-informed baseline provides a reference point against which the deterministic methods are evaluated, allowing the gain delivered by informed selection over chance placement to be quantified.

  \item \textbf{Greedy-Sensitivity.} Each candidate location is scored by its spectral sensitivity $I_i$ and the $K$ highest-ranked locations are retained in a single non-iterative pass. This isolates the contribution of spectral energy maximisation in the absence of any redundancy control.

  \item \textbf{Greedy-SMAC.} A sequential forward selection procedure in which the most sensitive location is initially selected; subsequent sensors are chosen iteratively as the candidate that minimises the mean pairwise SMAC with respect to the current set. This greedy strategy targets inter-sensor spectral redundancy but provides no guarantee of global optimality.

  \item \textbf{EFI-PCA.} Pseudo-mode shapes are obtained by truncated PCA of the raw acceleration records~\cite{nimityongskul2009} and passed to Kammer's Effective Independence criterion~\cite{kammer1991}. At each step, the Effective Independence Distribution is evaluated on the surviving candidate set and the DOF with the smallest $E_i$ is removed until $K$ sensors remain.

  \item \textbf{FDD+EFI.} Mode shapes are identified operationally via Frequency Domain Decomposition~\cite{brincker2001} by extracting the dominant left singular vector of the cross-spectral density matrix at each identified natural frequency; the resulting mode shape matrix is then passed to the same EFI selection \cite{kammer1991}. This combination represents an established OMA-based practice for model-free sensor placement.
\end{itemize}

The comparative evaluation employs four complementary performance metrics. The primary criterion is the QUBO objective cost $H(\bm{x})$ defined in Eq.~\eqref{eq:hamiltonian}, which jointly encodes the spectral sensitivity reward and the SMAC redundancy penalty and is therefore minimised by an effective placement. Two ancillary metrics decompose this cost into its constituent contributions: the total sensitivity $\sum_{i \in S} I_i$ quantifies the cumulative spectral energy of the selected set $S$ and is maximised by informative placements, whereas the mean pairwise SMAC,
\begin{equation}
  \bar{R} = \frac{2}{K(K-1)} \sum_{\substack{i<j \\ i,j \in S}} R_{ij},
  \label{eq:mean_mac}
\end{equation}
measures the average inter-sensor spectral correlation within $S$ and is minimised by spatially diverse configurations. Whenever exhaustive enumeration of the $\binom{M}{K}$ candidate subsets is computationally tractable, the optimality gap
\begin{equation}
  \mathrm{Gap} = 100 \times \frac{H(\bm{x}) - H^*}{|H^*|} \;\;[\%],
  \label{eq:opt_gap}
\end{equation}
is additionally reported, with $H^*$ denoting the global optimum. A zero gap certifies exact recovery of the optimal subset by the heuristic solver.

The investigation is conducted on three benchmark structures of increasing complexity, each chosen to test a distinct aspect of the framework. A planar Warren truss serves as a small-scale benchmark where exhaustive enumeration is feasible, enabling exact optimality gap computation. A three-dimensional shear building introduces a substantially larger candidate pool for which exhaustive search is infeasible, thereby testing the scalability of the proposed QUBO+SA against greedy and OMA-based alternatives. Finally, the Qatar University Grandstand provides experimental validation on a real steel frame using field-measured ambient vibration data, demonstrating applicability to operational infrastructure where no calibrated FEM is available. Detailed descriptions of each structure, sensor budgets, and search-space sizes are given in the respective case-study sections.

For all methods, the spectral sensitivity scores $I_i$ and the SMAC redundancy matrix $R_{ij}$ are computed once from the same set of ambient vibration records and reused across all trials, ensuring that performance differences arise solely from the placement algorithm and not from variations in data processing. The QUBO weights, $\alpha$ and $\beta$, are calibrated for each case study using Pareto-front knee detection on the sensitivity--redundancy trade-off. This calibration incurs very limited computational overhead, as the 21-point sensitivity analysis, performed with a reduced iteration budget for each weight ratio, completes in under one minute on a standard workstation across all three case studies.
 The SA temperature schedule $(T_i, T_f)$ together with the cooling exponent of Eq.~\eqref{eq:metropolis_sa} are common to all three case studies; the case-specific values of $\alpha/\beta$ together with the SA iteration budget $N_{\rm iter}$ and the number of independent restarts $N_{\rm restart}$ are reported alongside each structure in the corresponding sections. This structured comparison framework ensures that the proposed QUBO+SA method is evaluated fairly against a diverse set of established and contemporary alternatives, across multiple problem scales, and with respect to metrics that capture both solution quality and computational feasibility.

\section{Case Study 1: Warren Truss}
\label{sec:numerical1}

\begin{figure}[htbp]
    \centering
    \includegraphics[width=0.95\textwidth]{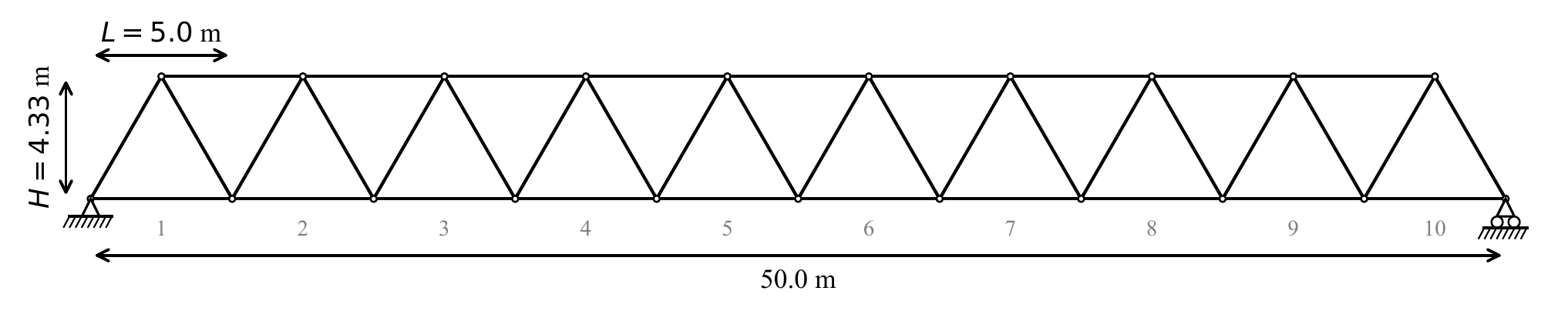}
    \caption{Warren truss: 21 nodes, 39 members, 50.0\,m span ($L = 5.0$\,m, $H = 4.330$\,m). Pin support (left), roller support (right).}
    \label{fig:warren_geometry}
\end{figure}

A simply-supported 10-bay Warren truss  (Figure~\ref{fig:warren_geometry}) serves as the first benchmark.  The structure comprises 21 nodes and 38 candidate dofs ($E=210$\,GPa, $\rho=7850$\,kg/m$^3$, $A=0.01$\,m$^2$) with panel length $L=5.0$\,m, height $H=4.330$\,m, and a total span of 50.0\,m, pinned at the left end and on a roller at the right.  Rayleigh damping is set to 2\% in the first two modes, and ambient excitation is simulated as white-noise ground acceleration (${\approx}\,0.01g$ RMS), yielding 100 independent records of 30\,s duration sampled at $f_s=1024$\,Hz.  The candidate pool consists of $M=38$ translational acceleration DOFs (excluding supports), and two sensor budgets are considered: $\binom{38}{6}\approx 2.76\times10^6$ subsets for $K=6$ and $\binom{38}{10}\approx 4.73\times10^8$ subsets for $K=10$.  At these scales exhaustive enumeration remains feasible, enabling exact verification of global optimality. The equations of motion are cast in state-space form and integrated via matrix-exponential time-stepping, well suited for linear time-invariant systems.  The analysis frequency band is set to $[f_{\min},\,f_{\max}] = [2,\,380]$\,Hz, which encompasses all structural natural frequencies of the truss (ranging from 4.63\,Hz to 253.7\,Hz) while remaining well within the Nyquist limit of 512\,Hz.  The Welch PSD is computed with a segment length $n_{\rm seg}=512$ samples (Hann window, 50\% overlap).

\subsubsection*{Sensitivity Analysis}

\begin{figure}[h]
\centering
\begin{subfigure}[b]{0.49\textwidth}
  \centering
  \includegraphics[width=\textwidth]{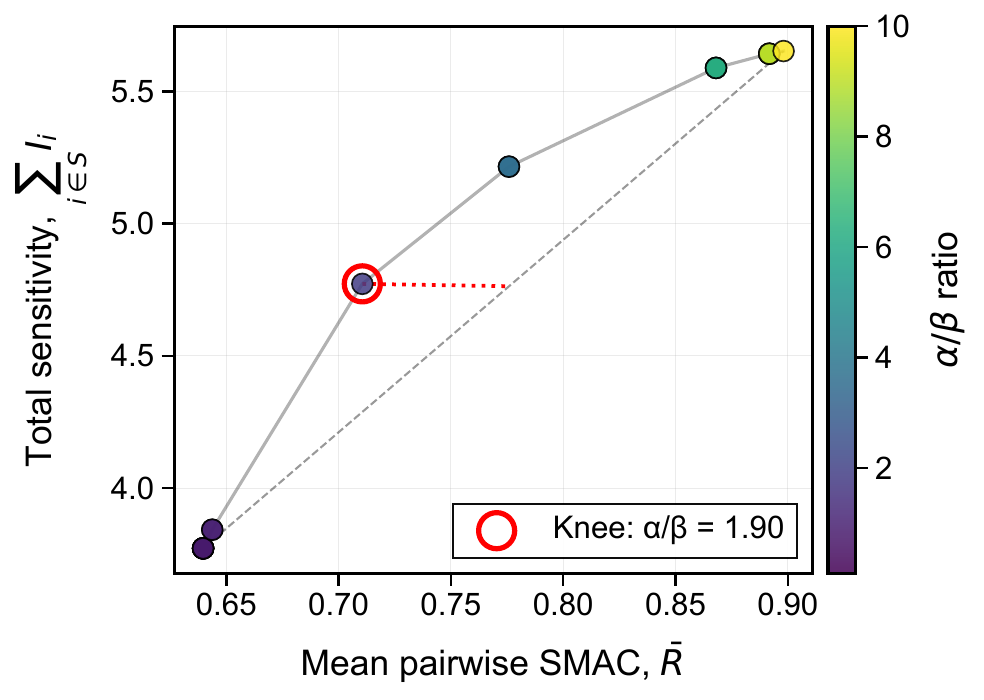}
  \caption{$K = 6$ sensors}
  \label{fig:pareto_k6}
\end{subfigure}
\hfill
\begin{subfigure}[b]{0.49\textwidth}
  \centering
  \includegraphics[width=\textwidth]{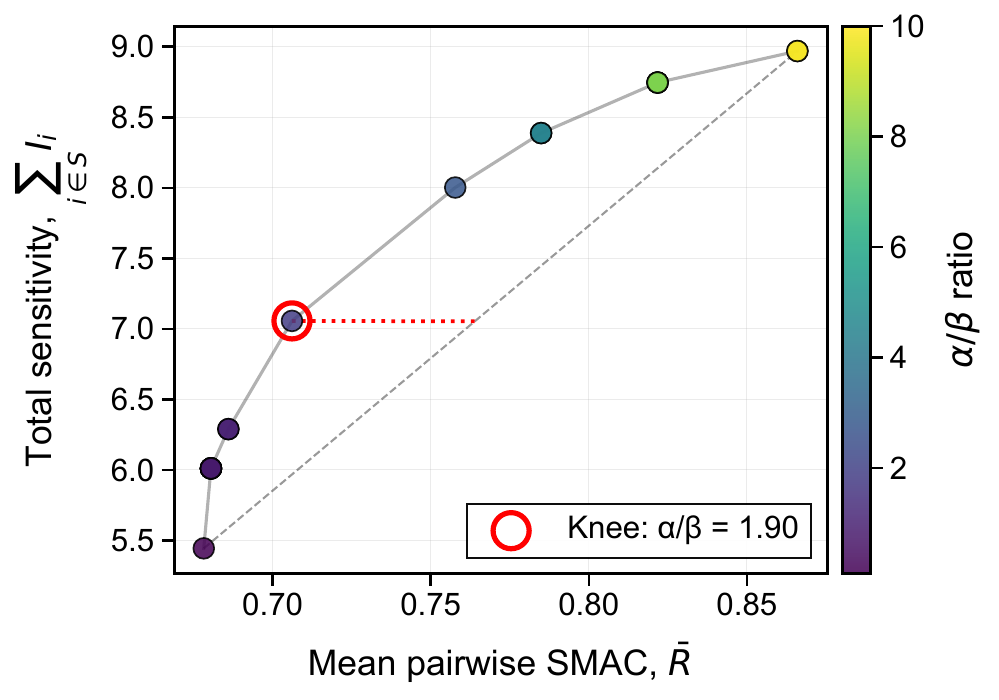}
  \caption{$K = 10$ sensors}
  \label{fig:pareto_k10}
\end{subfigure}
\caption{Pareto front analysis for the Warren truss. Each point represents a QUBO solution at a different $\alpha/\beta$ ratio (colour gradient). The knee points (red circles) at $\alpha/\beta = 1.9$ for both $K=6$ and $K=10$ identify a balanced sensitivity--redundancy trade-off.}
\label{fig:pareto_warren}
\end{figure}

The ratio $\alpha/\beta$ governs the trade-off between the two objectives in Equation~\eqref{eq:hamiltonian}. When $\alpha$ dominates, the solver prioritises high-energy locations; in contrast, a stronger $\beta$ emphasises redundancy minimisation. To calibrate this ratio, a Pareto front analysis is performed by fixing $\beta=1.0$ and sweeping $\alpha$ across 21 values: ten equally-spaced ratios from $0.1$ to $0.91$ at step $\Delta\alpha = 0.09$ (the redundancy-dominated regime) and eleven equally-spaced ratios from $1.0$ to $10.0$ at step $\Delta\alpha = 0.9$ (the sensitivity-dominated regime), with the finer resolution below unity reflecting the greater sensitivity of the placement to small changes of $\alpha$ when the redundancy term dominates the cost. For each ratio, SA solver is run for $N_{\rm iter} = 5{,}000$ iterations per restart over $N_{\rm restart} = 10$ independent restarts, using a common temperature schedule $(T_i = 5.0,\, T_f = 0.005)$. The two raw objectives of the best subset are recorded to construct the fronts in Figure~\ref{fig:pareto_warren}. The knee point is identified by the maximum orthogonal distance from the line joining the two Pareto extremes after normalising both axes to $[0,1]$, following the geometric ``Kneedle'' procedure~\cite{satopaa2011kneedle}, yielding $\alpha/\beta=1.9$ for both $K=6$ and $K=10$. Note in this figure that, as $K$ increases from 6 to 10, the entire front shifts toward higher total sensitivity and lower mean SMAC, reflecting the greater combinatorial freedom afforded by additional sensors. With these calibrated ratios, the QUBO is solved hereafter by SA with exponential cooling from $T_i = 5.0$ to $T_f = 0.005$ over $N_{\rm iter} = 5{,}000$ iterations per restart and $N_{\rm restart} = 5$ independent restarts from random $K$-subsets, for each of the two sensor budgets.

\subsection{Results and Discussion}

\begin{figure}[htbp]
    \centering
    \includegraphics[width=0.95\textwidth]{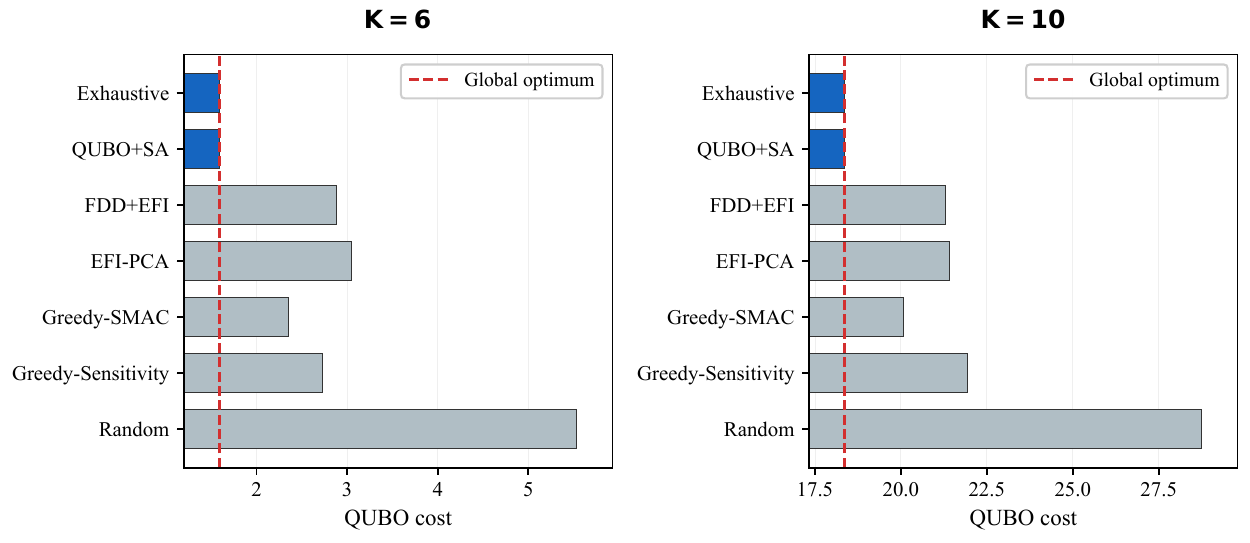}
    \caption{QUBO cost comparison for the Warren truss at $K=6$ and $K=10$. }
    \label{fig:warren_qubo_cost}
\end{figure}

Table~\ref{tab:warren_results} summarises the performance of the six methods across both sensor budgets, together with the exhaustive global optimum as a ground-truth reference. Four metrics are reported: the QUBO objective cost $H(\bm{x})$, the optimality gap relative to the exhaustive global optimum, the total spectral sensitivity $\sum_i I_i$, and the mean pairwise SMAC redundancy $\bar{R}$. Figure~\ref{fig:warren_qubo_cost} presents the QUBO cost incurred by each method and compares their performance against the exhaustive global optimum for both $K=6$ and $K=10$.
It is found that QUBO+SA matches the exhaustive global optimum exactly at both budgets, while every competitor incurs a substantial gap. At the tighter budget ($K=6$), the optimality gaps are substantially larger across all methods, whereas for $K=10$ they become markedly smaller, indicating improved relative performance under a less restrictive sensor budget. This widening at smaller $K$ indicates that the heuristics degrade more when the sensor budget is tight, consistent with each suboptimal early choice leaving fewer sensors to compensate. Among the baselines, Greedy-SMAC stays closest to the optimum at both budgets, whereas the OMA-based methods (EFI-PCA, FDD+EFI) incur the largest gaps among the informed methods at the tight $K=6$ budget and remain mid-ranked at $K=10$. In every case, however, all competitors remain well short of the exhaustive optimum that QUBO+SA recovers exactly. It is important to acknowledge that EFI-PCA and FDD+EFI do not optimise the proposed QUBO objective. Instead, they select layouts using EFI/FIM-based criteria derived from estimated modal quantities. Their optimality gaps should therefore be interpreted as departures from the proposed joint sensitivity--redundancy criterion, rather than solely as evidence of suboptimal optimisation under the same objective function. In addition, their reliance on intermediate mode-shape extraction may introduce estimation uncertainty that further affects the resulting layouts. 

\begin{table}[htbp]
\centering
\caption{Warren truss: performance comparison across six methods and the exhaustive global optimum for $K = 6$ and $K = 10$.}
\label{tab:warren_results}
\begin{tabular}{lccccccccc}
\toprule
\multirow{2}{*}{Method} & \multicolumn{4}{c}{$K = 6$ sensors} & & \multicolumn{4}{c}{$K = 10$ sensors} \\
\cmidrule{2-5}\cmidrule{7-10}
& Cost & Gap \% & Sens. & SMAC & & Cost & Gap \% & Sens. & SMAC \\
\midrule
Random & 5.53 & 247.7\% & 3.42 & 0.802 & & 28.75 & 56.5\% & 4.34 & 0.822 \\
Greedy-Sensitivity & 2.73 & 71.7\% & 5.65 & 0.898 & & 21.93 & 19.4\% & 8.97 & 0.866 \\
Greedy-SMAC & 2.36 & 48.0\% & 3.84 & 0.644 & & 20.08 & 9.3\% & 5.55 & 0.680 \\
EFI-PCA & 3.04 & 91.3\% & 3.92 & 0.700 & & 21.40 & 16.5\% & 6.20 & 0.737 \\
FDD+EFI & 2.88 & 81.1\% & 4.49 & 0.761 & & 21.29 & 15.9\% & 7.47 & 0.789 \\
QUBO+SA & 1.59 & 0.0\% & 4.77 & 0.711 & & 18.37 & 0.0\% & 7.06 & 0.706 \\
Exhaustive & 1.59 & 0.0\% & 4.77 & 0.711 & & 18.37 & 0.0\% & 7.06 & 0.706 \\
\bottomrule
\end{tabular}
\end{table}

\begin{figure}[htbp]
    \centering
    \includegraphics[width=0.95\textwidth]{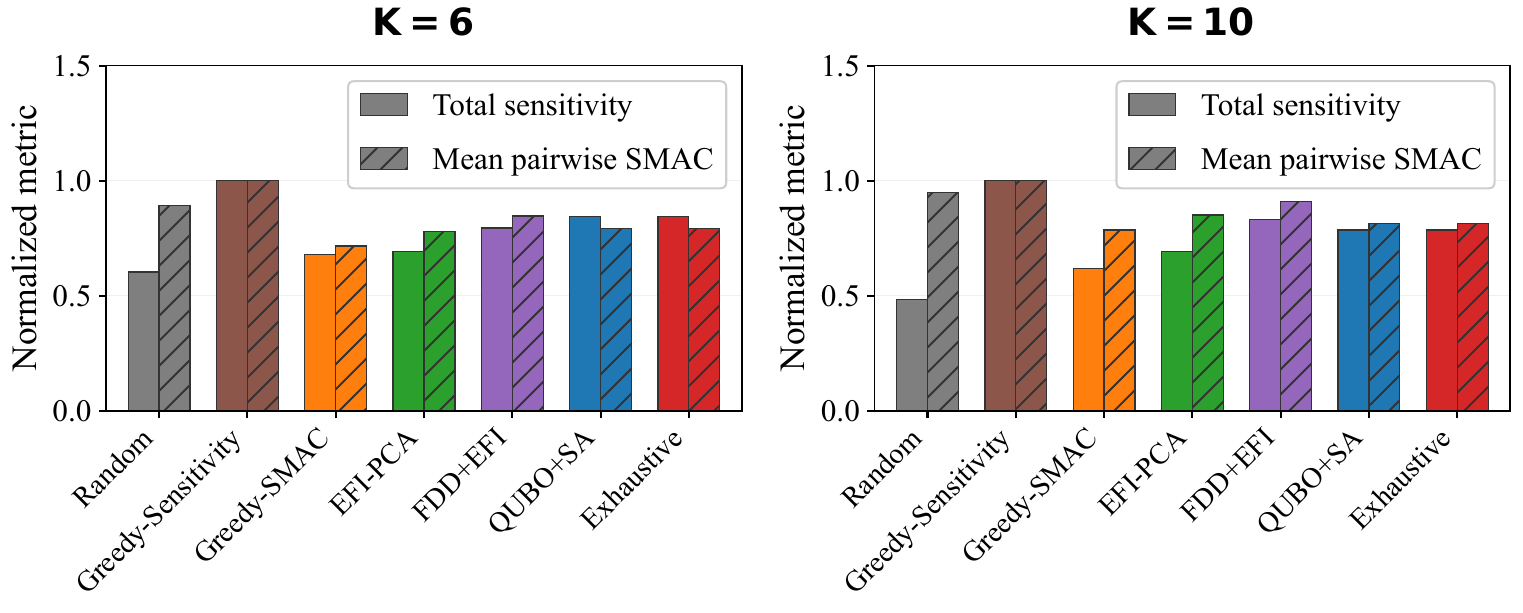}
    \caption{Normalised total sensitivity (solid) and mean SMAC redundancy (hatched) for the Warren truss. }
    \label{fig:warren_method_comparison}
\end{figure}

To understand the source of these gaps, the QUBO cost is decomposed into its sensitivity and redundancy components in Figure~\ref{fig:warren_method_comparison}. Greedy-Sensitivity achieves the highest total sensitivity by selecting the six most energetic DOFs, but it also incurs the highest mean SMAC redundancy among all methods. The high-sensitivity DOFs are concentrated in the two periphery bands of the truss, and the modes that excite these locations also drive their spectral content into close alignment, so the resulting placement contains strongly correlated sensor pairs both within and between the two clusters. Greedy-SMAC takes the opposite approach and attains the lowest mean SMAC, but its total sensitivity collapses to a level close to the Random baseline because the algorithm enforces spatial separation without any regard for the spectral energy of the locations it selects. QUBO+SA is the only method that matches the Exhaustive solution, achieving both a high total sensitivity and a moderate mean SMAC simultaneously, a balance that neither single-objective greedy baseline attains. QUBO+SA differs from the greedy baselines in a structural sense. The SMAC redundancy populates the off-diagonal entries of $\bm{Q}$, and every candidate swap during SA is evaluated against all pairwise penalties simultaneously, resulting in sensor subsets whose joint redundancy is explicitly controlled. Single-objective greedy heuristics, which accumulate pairwise decisions one sensor at a time, struggle to replicate this collective evaluation.

\begin{figure}[ht]
\centering
\includegraphics[width=0.95\textwidth]{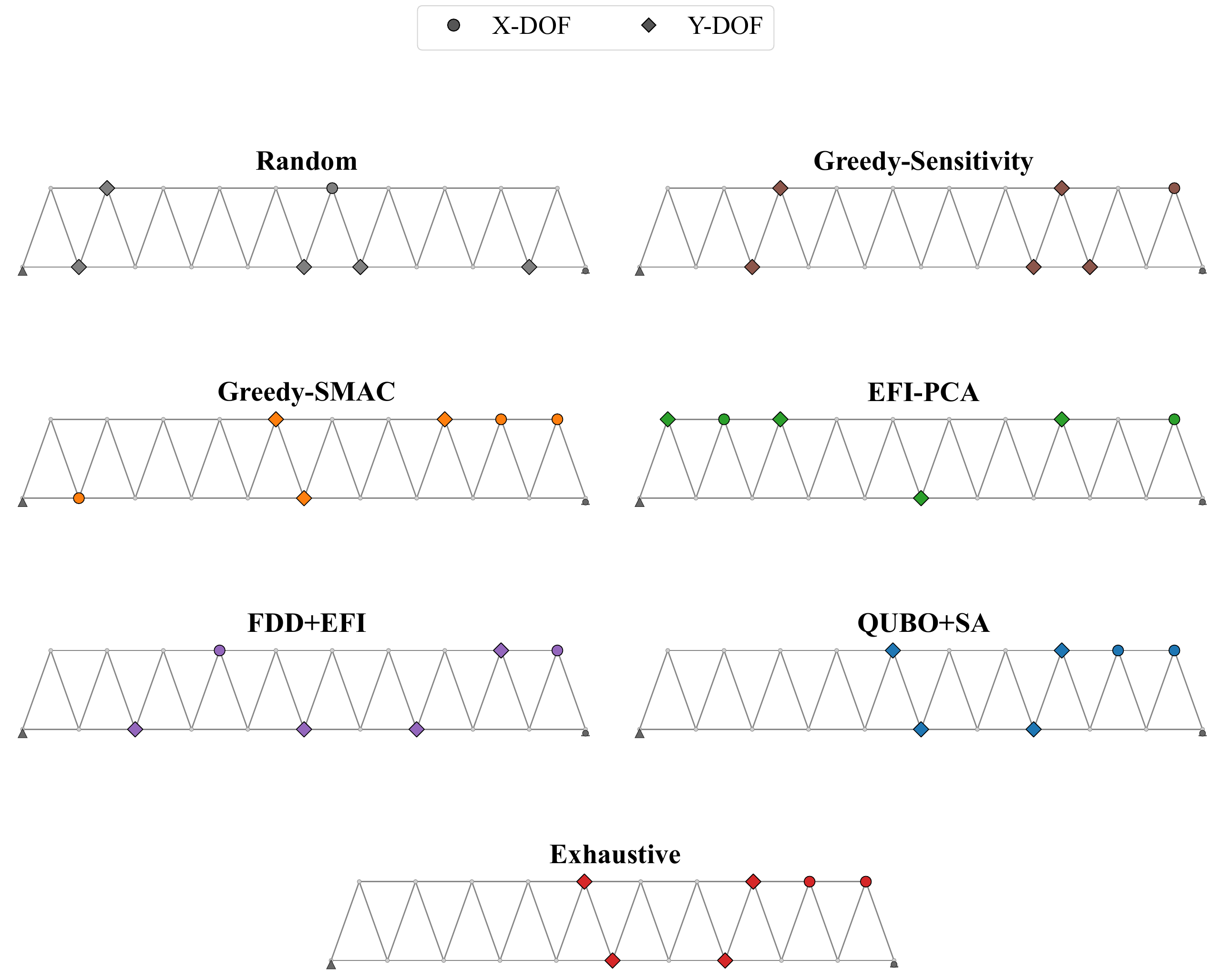}
\caption{Sensor placements on the Warren truss for $K=6$.}
\label{fig:truss_sensors_k6}
\end{figure}

The resulting sensor layouts for each method are illustrated in Figure~\ref{fig:truss_sensors_k6} for $K=6$; the $K=10$ layouts are omitted for brevity. QUBO+SA and Exhaustive produce identical placements, combining two moderate-sensitivity sensors near mid-span with four high-sensitivity DOFs concentrated in the right half of the structure. This combination retains the most informative locations identified by the sensitivity field while ensuring that part of the array lies away from the dominant high-energy cluster. Greedy-Sensitivity, lacking any redundancy term, simply selects the six highest individual sensitivities, which in this dataset split between two high-response zones at the left and right peripheries of the truss; the resulting two-cluster placement carries substantial inter-sensor spectral correlation. Greedy-SMAC, by construction, favours spatial separation and therefore includes both a mid-span sensor and low-sensitivity periphery locations, depressing its total sensitivity to near-Random levels. This contrast explains the failure of both greedy heuristics to recover the optimum. Choosing sensors sequentially ignores the interactions among the full set of $K$ sensors, whereas the QUBO formulation captures all pairwise interactions and allows SA to optimise them collectively.

\subsection{Verification of a Roving Sensor Campaign}

A practical advantage of the spectral formulation is that the redundancy matrix ($\bm{R}$) depends solely on the record-averaged magnitude spectrum of each candidate sensor location (\Cref{eq:fft_band,eq:mac_matrix}), while the sensitivity score ($I_i$) is likewise evaluated from a single-channel measurement. Because both quantities are built from magnitude spectra alone, they are invariant to the absolute recording time of each channel, and assembling ($\bm{Q}$) therefore does not require phase-synchronised multi-channel acquisition. The principal requirement is that all records share the same sampling frequency $f_s$ and record duration $T$, so that the frequency bands and frequency resolution match across channels. Subject to this condition, the spectra associated with different candidate locations may be collected at different times, as in roving sensor campaigns where a limited set of instruments is sequentially repositioned across the structure. This capability is demonstrated herein using the Warren truss benchmark with $K=10$.

To emulate a roving deployment, 100 records of 60 s are generated under identical stationary excitation conditions. For each candidate location, a 30 s segment is extracted from every record using an independently selected random starting offset, resulting in mutually asynchronous measurements across the 38 channels, with an average temporal misalignment of approximately 10 s. This setup represents an extreme roving scenario in which the recording windows of different channels are not phase-synchronised, eliminating the cross-spectral phase information that classical synchronous OMA pipelines rely on. The sensitivity scores and record-averaged SMAC values are then recomputed from the asynchronous segments, and the complete evaluation is carried out to compare sensor configurations against the reference synchronous case.

\begin{figure}[htbp]
    \centering
    \includegraphics[width=0.95\textwidth]{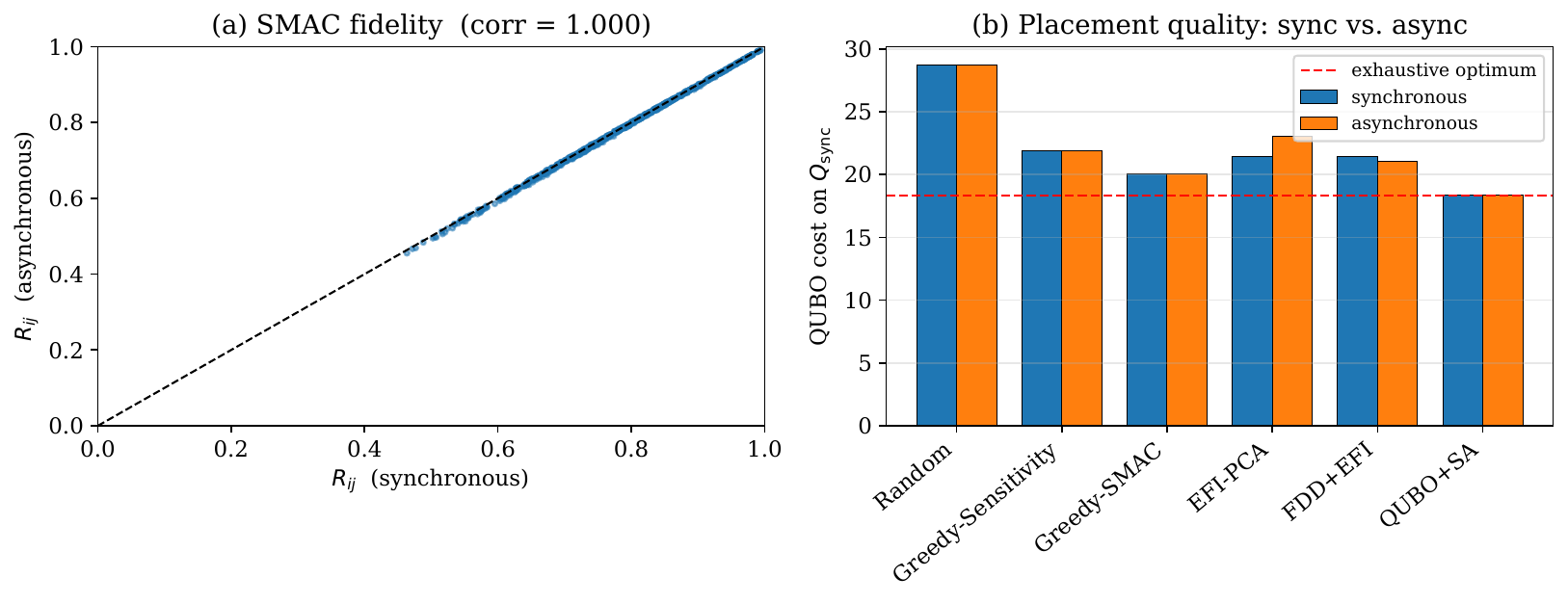}
    \caption{Demonstration of roving sensor campaign on the Warren truss ($K=10$).
    (a)~Record-averaged SMAC values computed from synchronous and from
    asynchronous measurements. (b)~QUBO cost comparison between the synchronous and asynchronous measurement procedures.}
    \label{fig:roving_warren}
\end{figure}

The QUBO+SA placement obtained from the asynchronous data is identical to that obtained from the synchronous case and exactly matches the exhaustive global optimum, yielding zero optimality gap with all ten sensors correctly recovered. The two purely spectral baselines, Greedy-Sensitivity and Greedy-SMAC, are likewise unaffected, as they too rely exclusively on per-channel magnitude statistics. In contrast, the two OMA-based approaches return different placements under asynchronous acquisition, because they depend on inter-channel covariance (EFI-PCA) and cross-spectral density (FDD+EFI) that are corrupted by the temporal misalignment; EFI-PCA in particular loses accuracy. Figure~\ref{fig:roving_warren} summarises these findings: the record-averaged SMAC values for the synchronous and asynchronous datasets are nearly indistinguishable (Figure~\ref{fig:roving_warren}(a), correlation $1.00$), while the asynchronous QUBO+SA solution attains the same cost as the exhaustive optimum (Figure~\ref{fig:roving_warren}(b)). Overall, the results demonstrate that, for this benchmark, the QUBO matrix can be constructed from non-synchronous roving measurements without any loss of optimality. This robustness is enabled by the magnitude-only formulation, which does not depend on cross-channel phase information, in contrast to OMA-based methods that inherently rely on phase consistency across measurement channels.

\section{Case Study 2: Three-Storey Shear Building}
\label{sec:numerical2}

\begin{figure}[htbp]
    \centering
    \includegraphics[width=0.65\textwidth]{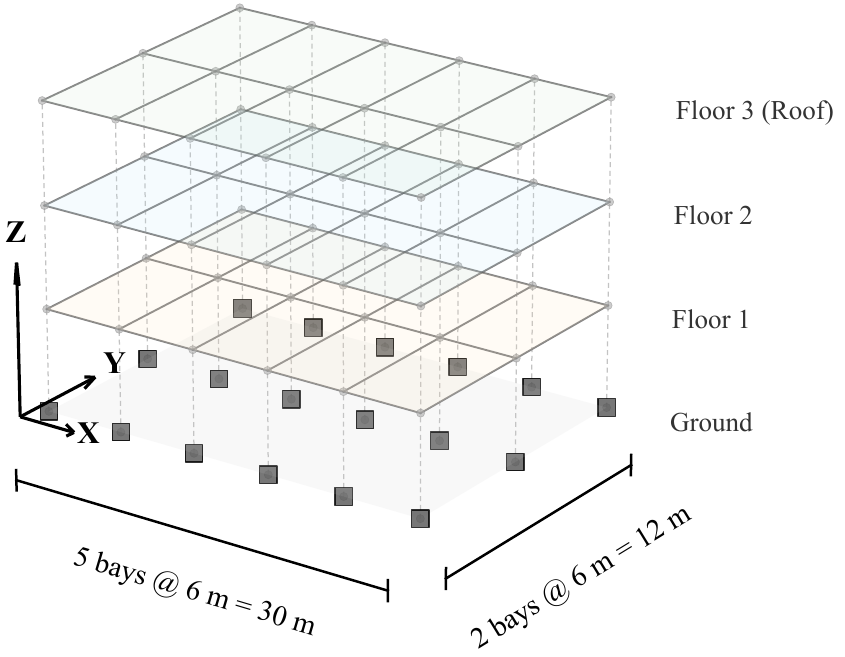}
    \caption{Three-storey steel frame geometry with annotated bay widths and storey heights.}
    \label{fig:shear_building_geometry}
\end{figure}

The second benchmark considers a transition from a planar truss to a three-dimensional steel frame as shown in Figure~\ref{fig:shear_building_geometry}, thereby introducing two challenges not present in Case Study~1. First, the candidate sensor pool includes all three translational DOFs at each joint. Second, the search space grows to a scale where exhaustive enumeration is no longer feasible.

The structure is a three-storey moment-resisting steel frame with fixed support at ground level (Figure~\ref{fig:shear_building_geometry}); the global stiffness matrix $\bm{K}$ and lumped mass matrix $\bm{M}$ are taken from the SAP2000 model provided with the OSP-SAP benchmark~\cite{ospsap2025}. Rayleigh damping is set to 2\,\% at the first two natural frequencies. Ambient-vibration response is generated by modal superposition, where the number of retained modes is selected automatically as the minimum required to reach 90\,\% cumulative translational mass participation. This criterion yields 46 modes, covering the frequency range 1.16--63.84\,Hz and capturing 91.6\% cumulative translational mass participation.  A total of 100 independent records of 30\,s duration are produced using a fixed random seed at 200 Hz sampling frequency. The highest retained mode frequency is $\approx 63.8$\,Hz, well below the Nyquist limit of 100\,Hz. The candidate pool comprises $M = 162$ translational acceleration DOFs at the 54 beam-column joints, and a budget of $K = 10$ sensors is specified, yielding a search space of $\binom{162}{10} \approx 2.58 \times 10^{15}$ possible placements, substantially larger than the Warren truss at the same budget. The analysis frequency band is set to $[f_{\min},\,f_{\max}] = [0.58,\,100.0]$\,Hz, covering all 46 retained modes with adequate margins. The Welch PSD is computed with a segment length $n_{\rm seg}=1024$ samples (Hann window, 50\,\% overlap), giving a frequency resolution $\Delta f = f_s / n_{\rm seg} \approx 0.20$\,Hz.

\subsection*{Sensitivity Analysis}

\begin{figure}[htbp]
    \centering
    \includegraphics[width=0.7\textwidth]{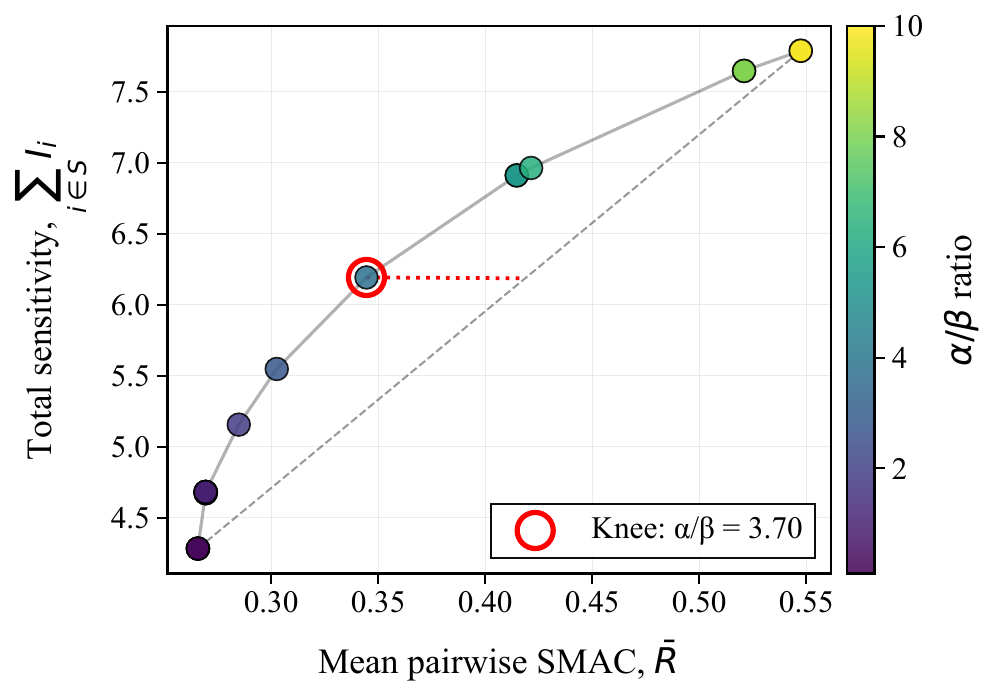}
    \caption{Pareto front for the shear building ($K=10$). The knee point at $\alpha/\beta = 3.7$ is the most sensitivity-weighted of the three case studies.}
    \label{fig:pareto_shear}
\end{figure}

The Pareto front analysis is repeated for the shear building (Figure~\ref{fig:pareto_shear}) using the same 21-point $\alpha$ grid and the same per-ratio SA budget as in Case Study~1 ($N_{\rm iter} = 5{,}000$, $N_{\rm restart} = 10$, common temperature schedule). The resulting front is steeper and more concave than for the Warren truss, reflecting the richer modal structure of a 3D frame. The knee-point analysis identifies $\alpha/\beta = 3.7$, the most sensitivity-weighted ratio of the three case studies; the dense, strongly correlated modal spectra of the 3D frame compress the achievable reduction in redundancy, so the data-driven trade-off settles at a comparatively sensitivity-weighted operating point. With the calibrated ratio, the QUBO is solved by Simulated Annealing using the same temperature schedule as the Warren truss ($T_i = 5.0$, $T_f = 0.005$, exponential cooling) but with $N_{\rm iter} = 10{,}000$ iterations per restart and $N_{\rm restart} = 10$ independent restarts. The iteration budget and restart count are increased relative to the smaller benchmarks to account for the substantially larger 162-DOF search space ($\binom{162}{10} \approx 2.58 \times 10^{15}$ subsets).

\subsection{Results and Discussion}

\begin{table}[htbp]
\centering
\caption{Shear building: performance comparison across six methods for $K = 10$.}
\label{tab:shear_results}
\begin{tabular}{lccc}
\toprule
Method & Cost & Sens. & SMAC \\
\midrule
Random & 7.79 & 2.46 & 0.375 \\
Greedy-Sensitivity & $-$0.27 & 8.24 & 0.672 \\
Greedy-SMAC & 2.54 & 2.61 & 0.271 \\
EFI-PCA & 7.78 & 7.03 & 0.751 \\
FDD+EFI & 5.29 & 4.88 & 0.519 \\
QUBO+SA & $-$7.41 & 6.19 & 0.344 \\
\bottomrule
\end{tabular}
\end{table}

\begin{figure}[htbp]
    \centering
    \includegraphics[width=0.6\textwidth]{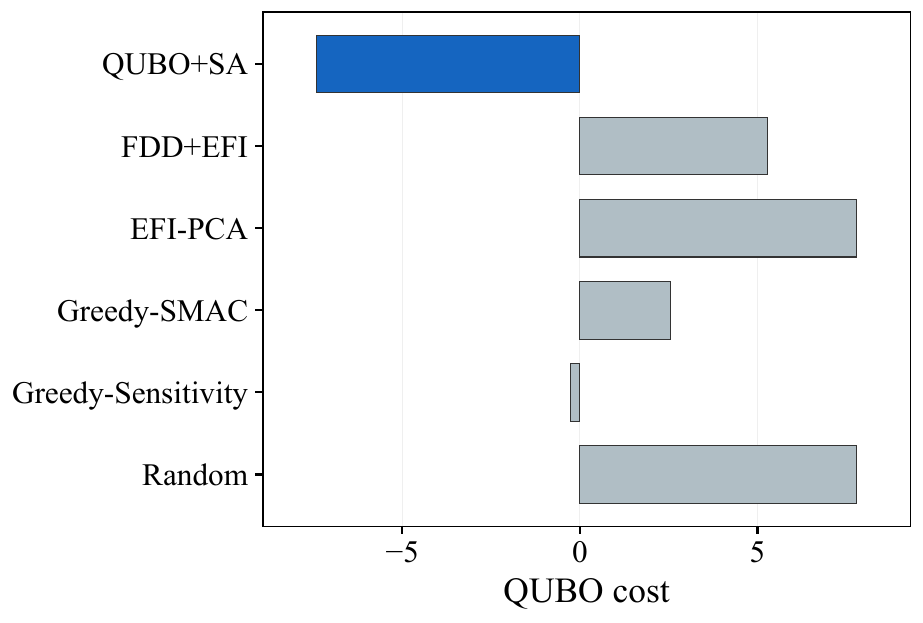}
    \caption{QUBO cost comparison for the shear building ($K=10$).  }
    \label{fig:shear_qubo_cost}
\end{figure}

Table~\ref{tab:shear_results} summarises the performance of all six methods. Unlike the Warren truss, exhaustive enumeration is infeasible here ($\binom{162}{10} \approx 2.58 \times 10^{15}$ subsets), so no ground-truth optimum is available. QUBO+SA achieves the lowest QUBO cost, the only method for which the sensitivity reward substantially outweighs the redundancy penalty at the calibrated $\alpha/\beta = 3.7$. Greedy-Sensitivity also reaches a negative cost by maximising informativeness, but at the expense of substantially higher mean SMAC redundancy than QUBO+SA, confirming that single-objective greedy selection struggles to balance both criteria simultaneously. The difficulty of this trade-off grows sharply with the candidate pool size, as already observed in Case Study~1. The comparison is further illustrated in Figure~\ref{fig:shear_qubo_cost}, which presents the QUBO cost comparison graphically. It is noted in this figure that the performance gaps between QUBO+SA and the remaining methods are far wider than those observed on the Warren truss, reflecting the combinatorial explosion from $M=38$ to $M=162$ candidates. At this scale, greedy and modal methods are more likely to suffer from the sequential-selection effect and modal-estimation errors.

\begin{figure}[htbp]
    \centering
    \includegraphics[width=0.8\textwidth]{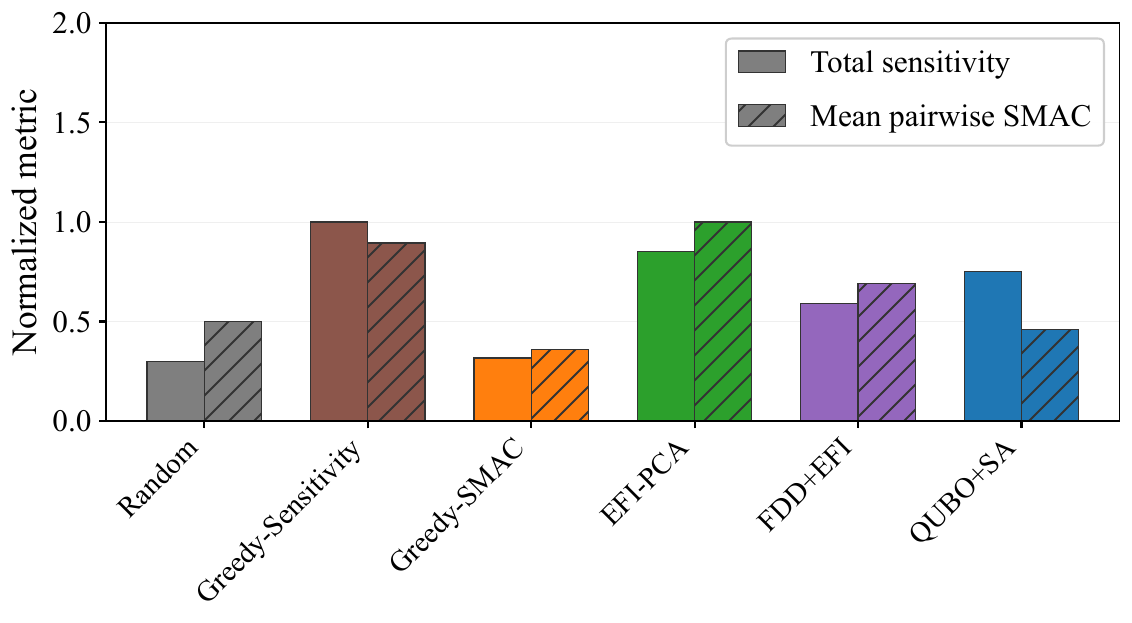}
    \caption{Normalised total sensitivity (solid) and mean SMAC redundancy (hatched) for the shear building ($K=10$).  Only QUBO+SA achieves simultaneously high sensitivity and low redundancy.}
    \label{fig:shear_method_comparison}
\end{figure}

Decomposing the QUBO cost into its sensitivity and redundancy components in Figure~\ref{fig:shear_method_comparison} reveals the reason for this difference. Greedy-Sensitivity achieves the highest sensitivity by selecting the most energetic DOFs, but those DOFs share strongly correlated spectral content and produce a mean SMAC substantially higher than that of QUBO+SA. Greedy-SMAC takes the opposite path and attains the lowest redundancy at the expense of sensitivity, which drops to near-Random levels. This single-objective trade-off is already apparent in Case Study~1, but in this case study, it is considerably more evident. QUBO+SA recovers a placement that neither single-objective heuristic finds, combining substantial sensitivity with the second-lowest mean SMAC overall to jointly minimise the QUBO objective.

\subsection{Modal Observability Validation}
To provide a more objective assessment of sensor-placement quality independent of the QUBO optimization criterion, all solutions are evaluated using the log-determinant of the mass-weighted mode-shape Gram matrix, $\log \det \left( \bm{\Phi}_S \bm{\Gamma}^{2} \bm{\Phi}_S^{\top} \right),$ where $\bm{\Phi}_S \in \mathbb{R}^{K\times N}$ contains the mass-normalised mode-shape ordinates at the $K=10$ selected DOFs for the $N=46$ retained modes, and $\bm{\Gamma}^{2}=\mathrm{diag}(\gamma_k^{2})$ collects the squared modal participation factors $\gamma_k$. Under the standard assumptions of zero-mean Gaussian measurement noise and a uniform prior on modal amplitudes, this Gram plays the role of the Fisher information for the observed modal amplitudes, so that maximising its log-determinant can be regarded as a D-optimal experimental-design criterion. Modes with larger participation factors therefore exert greater influence on the objective. For the benchmark structure, the first ten modes account for approximately 65\% of the total participating mass, whereas the remaining 36 higher-frequency modes contribute only 26\% in aggregate, so the criterion preferentially rewards configurations that capture the dominant global dynamics.

 Because the sensor budget is smaller than the mode count ($K = 10 < N = 46$), the modal-space Fisher information matrix has rank at most $K$ and is therefore singular, so its log-determinant would be $-\infty$ for every candidate layout. The equivalent sensor-space Gram matrix $\bm{\Phi}_S \bm{\Gamma}^{2} \bm{\Phi}_S^{\top} \in \mathbb{R}^{K \times K}$ is adopted instead. This matrix shares the same non-zero eigenvalues as the modal-space Fisher information matrix and thus provides an equivalent D-optimal objective in the under-instrumented regime. When the selected sensor configuration yields a full-row-rank sensing matrix, the sensor-space Gram matrix is positive definite, and its log-determinant measures the overall information content captured by the selected sensors.

\begin{figure}[htbp]
    \centering
    \includegraphics[width=0.75\textwidth]{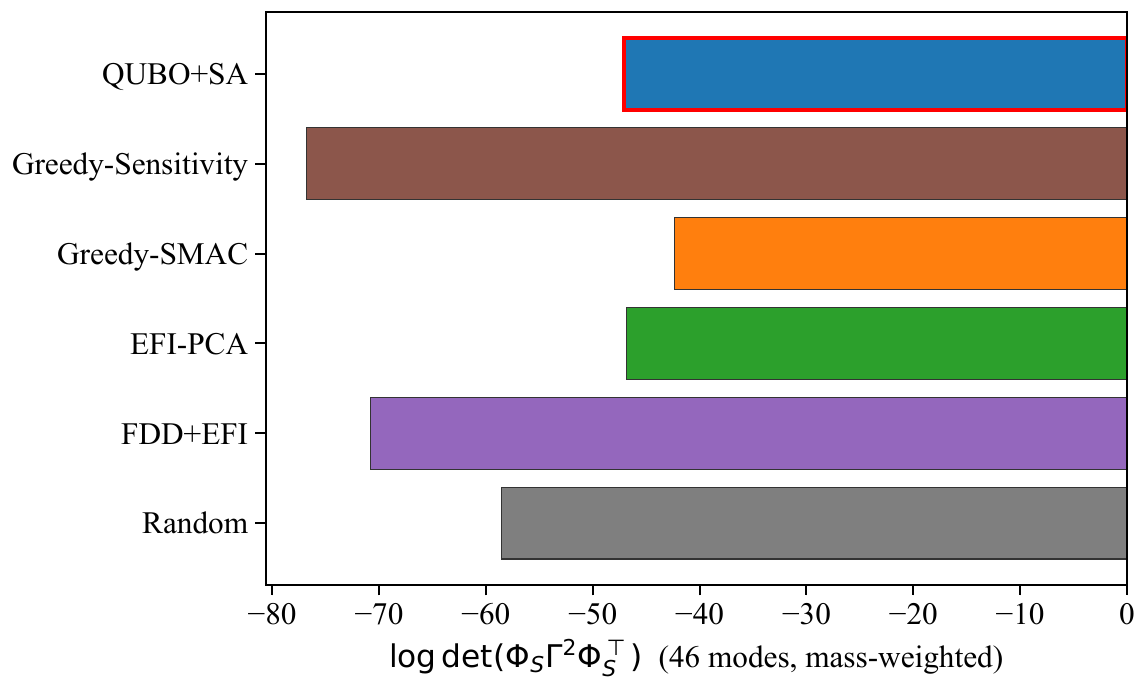}
    \caption{Log-determinant of the mass-weighted mode-shape Gram matrix $\bm{\Phi}_S\bm{\Gamma}^2\bm{\Phi}_S^{\!\top}$ across all 46 retained modes for the shear building ($K=10$). }
    \label{fig:fim_validation}
\end{figure}

Figure~\ref{fig:fim_validation} reports the metric across all six methods. Greedy-SMAC attains the highest log-determinant, with EFI-PCA  and QUBO+SA  following closely and effectively tied; Random, FDD+EFI, and Greedy-Sensitivity rank progressively lower. This ordering is instructive, as the two highest-scoring methods are those whose own objectives are most closely aligned with the metric. Greedy-SMAC minimises inter-sensor redundancy directly, which the log-determinant explicitly rewards, although it does so at near-random sensitivity. EFI-PCA scores comparably because the Effective Independence criterion it maximises is itself a D-optimality measure defined on the mode-shape matrix, and is thus closely related to the mass-weighted Gram evaluated here. Against this backdrop, QUBO+SA is notable for matching EFI-PCA and approaching Greedy-SMAC despite never optimising the log-determinant, while retaining the third-highest sensitivity in the table and the lowest joint QUBO cost reported in Table~\ref{tab:shear_results}. The remaining methods rank lower for distinct reasons: Greedy-Sensitivity selects high-energy degrees of freedom without regard to redundancy, and FDD+EFI trails EFI-PCA because its operational mode shapes, extracted at the strongest response peaks, form a less representative modal basis for the mass-weighted criterion than the principal components used by EFI-PCA.

Overall, the result is best read as a validation of QUBO+SA against an independent observability criterion, rather than as a ranking of the baselines. By construction, the metric favours methods whose objectives are aligned with it, so the redundancy-minimising Greedy-SMAC and the independence-maximising EFI-PCA attain the highest scores, as expected. The significant finding is that QUBO+SA attains a comparable log-determinant without optimising this criterion, purely as a by-product of balancing spectral sensitivity against SMAC redundancy. That a model-free, data-driven formulation matches specialised observability- and independence-based methods on their own metric, while simultaneously achieving the lowest joint cost and a higher sensitivity than the redundancy-minimising baseline, indicates that the SMAC penalty is well aligned with physical modal observability in the finite-element sense. QUBO+SA is not expected to lead this metric, as the log-determinant forms no part of its objective; its strength lies in balancing the two competing spectral criteria rather than optimising either in isolation.

\section{Case Study 3: Qatar University Grandstand (Experimental Validation)}
\label{sec:numerical3}

The preceding case studies are based on numerically simulated vibration data; therefore, the performance of the QUBO framework under experimental conditions remains unestablished. To address this, Case Study 3 applies the complete pipeline to experimental vibration data collected from the Qatar University Grandstand (QUGS), a laboratory-scale steel frame benchmark representative of grandstand structures subjected to crowd-induced loading during normal operation~\cite{abdeljaber2016,avci2022,abdeljaber2017}. The analysis is conducted entirely using raw acceleration records from the undamaged structure, sourced from the publicly available dataset (\url{https://onur-avci.com/benchmark/}).

\begin{figure}[htbp]
    \centering
    \includegraphics[width=0.55\textwidth]{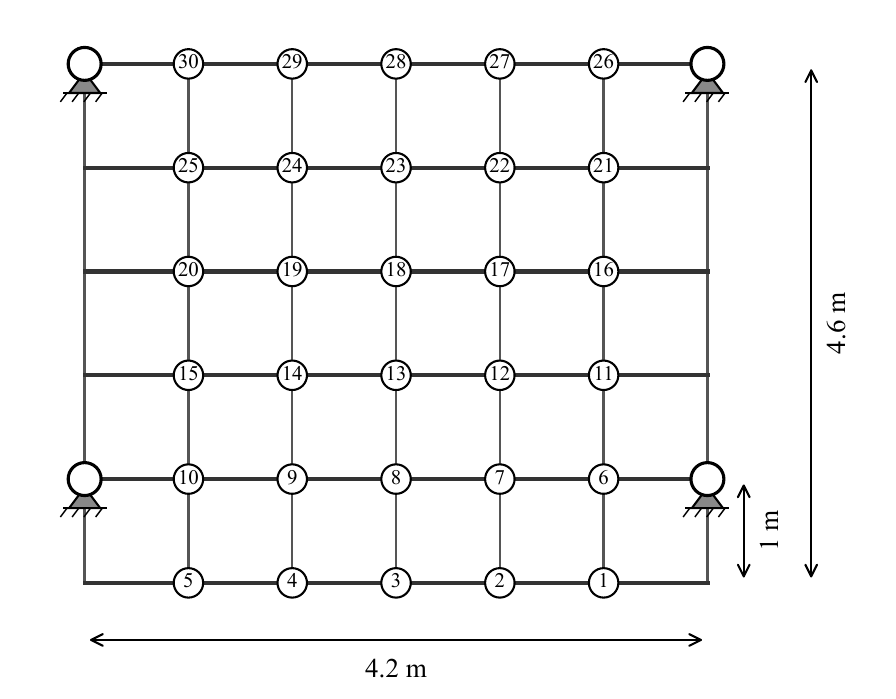}
    \caption{Plan view of the Qatar University Grandstand Simulator (QUGS) steel frame. Numbered circles denote the 30 bolted joints instrumented with accelerometers; triangles indicate the four column supports. }
    \label{fig:qatar_structure}
\end{figure}

\begin{figure}[htbp]
    \centering
    \includegraphics[width=0.6\textwidth]{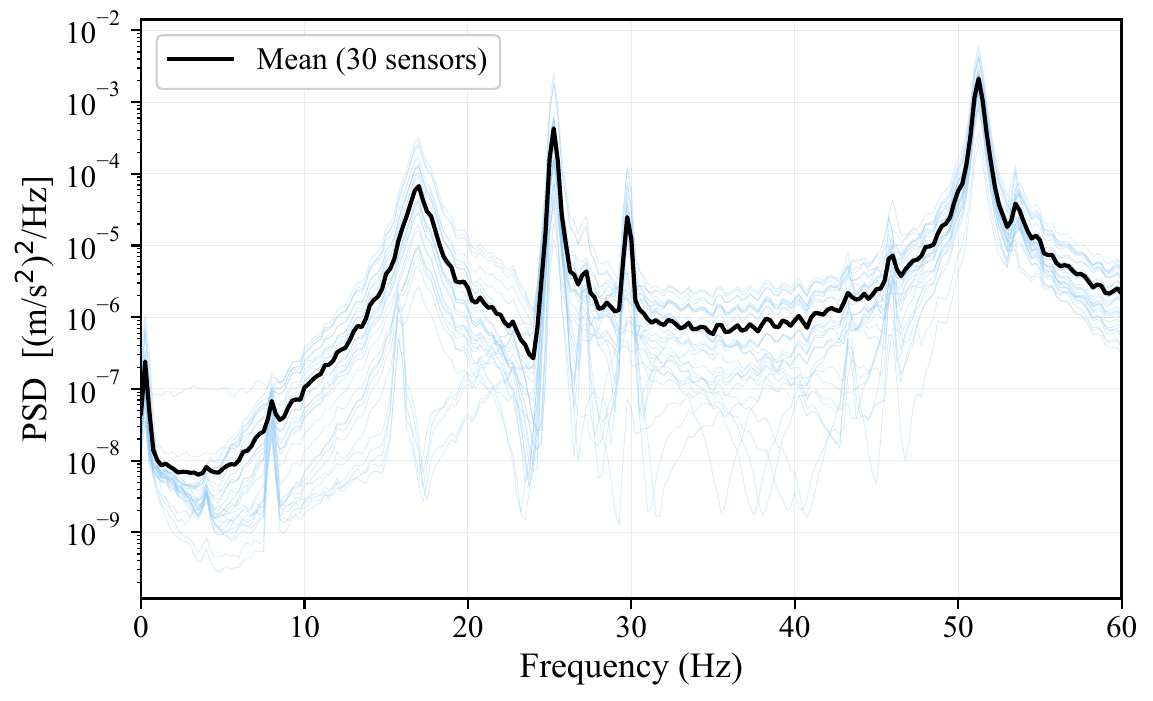}
    \caption{Power spectral density overlay of all 30 measurement channels on the Qatar Grandstand (0--60\,Hz). }
    \label{fig:qatar_psd}
\end{figure}

The QUGS is a laboratory-scale steel grandstand spanning $4.2\,\text{m} \times 4.2\,\text{m}$ in plan, composed of eight girders (4.6\,m span) and 25 filler beams supported by four columns approximately 1.65\,m high. The instrumented girder-to-beam connections with accelerometers are shown in Figure \ref{fig:qatar_structure}. For the benchmark experiment used here, controlled broadband (white-noise) excitation was applied by an electrodynamic shaker, and vertical acceleration was recorded at all 30 joints simultaneously~\cite{abdeljaber2017}. The monitoring dataset comprises $M = 30$ measurement locations distributed across the steel frame, with vertical acceleration recorded at a sampling rate of $f_s = 1024$\,Hz (Nyquist frequency 512\,Hz). A total of $N = 25$ independent records of 10\,s duration each are used, providing approximately 250\,s. To identify the structural bandwidth prior to sensor placement, the power spectral density (PSD) of all 30 measurement channels is estimated using Welch's method ($n_\text{seg} = 4096$ samples, Hann window, 50\,\% overlap, frequency resolution $\Delta f = 0.25$\,Hz). The resulting spectral overlay is presented in Figure~\ref{fig:qatar_psd}. Four well-separated resonance peaks are observed in the 0--60\,Hz range, consistent with the bending-dominated dynamic behaviour reported for this lightweight steel grandstand~\cite{abdeljaber2016}. Based on this observed spectral content, the frequency band $[0,\, 60]$\,Hz is adopted for the sensitivity and SMAC computations, ensuring that all four structurally significant peaks are retained while the low-energy region above 60\,Hz is excluded.

In the subsequent OSP analyses, a budget of $K = 5$ sensors is specified, yielding $\binom{30}{5} = 142{,}506$ possible placements. At this scale, exhaustive enumeration remains computationally feasible (completing in under 0.1\,s), which again enables exact verification of global optimality and provides a rigorous ground-truth reference.

\subsection*{Sensitivity Analysis}

\begin{figure}[htbp]
    \centering
    \includegraphics[width=0.5\textwidth]{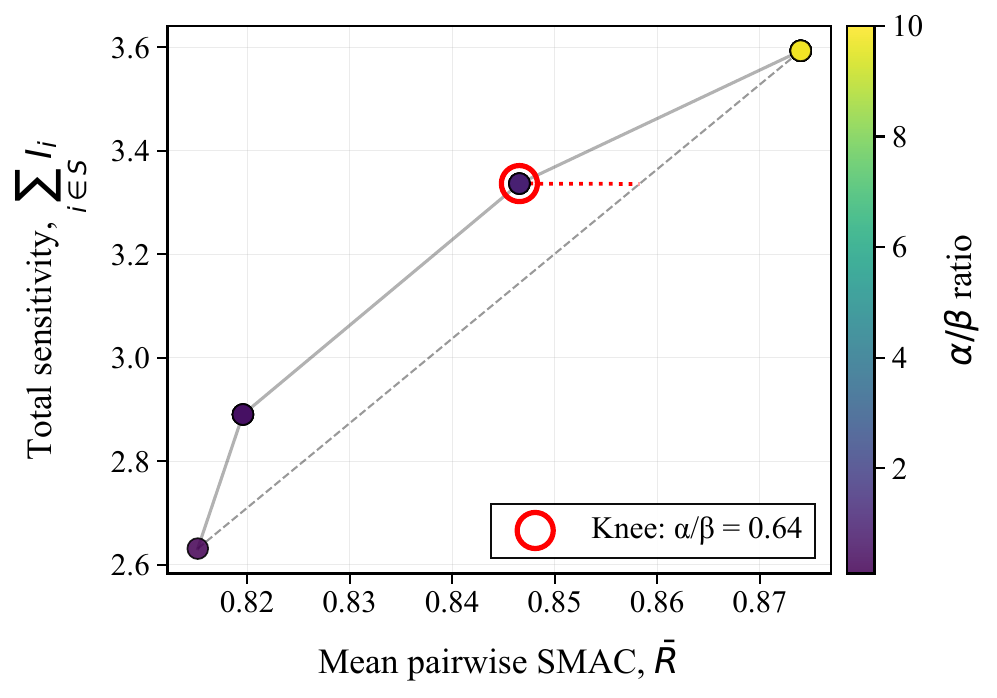}
    \caption{Pareto front for the Qatar Grandstand ($K=5$). }
    \label{fig:pareto_qatar}
\end{figure}

The Pareto front sweep (Figure~\ref{fig:pareto_qatar}) is performed with the same 21-point $\alpha$ grid and the same per-ratio SA budget as in Case Study~1 ($N_{\rm iter} = 5{,}000$, $N_{\rm restart} = 10$, common temperature schedule). The resulting trade-off landscape differs qualitatively from both previous case studies: unlike the smooth, concave fronts observed for the Warren truss and shear building, the Qatar curve exhibits a stepped profile with a limited number of distinct Pareto-optimal solutions across the 21 swept ratios. This discretisation arises because the small candidate pool ($M = 30$) and tight sensor budget ($K = 5$) limit the number of structurally distinct subsets that can lie on the efficiency frontier, a consequence of the low combinatorial dimensionality. The knee point at $\alpha/\beta = 0.64$ represents a balanced trade-off between sensitivity and redundancy for this structure. With this calibrated ratio, the QUBO is solved by SA using the same temperature schedule as the Warren truss ($T_i = 5.0$, $T_f = 0.005$, exponential cooling) with $N_{\rm iter} = 5{,}000$ iterations per restart and $N_{\rm restart} = 5$ independent restarts from random $K$-subsets.

\subsection{Results and Discussion}

\begin{table}[htbp]
\centering
\caption{Qatar University Grandstand: performance comparison across six methods and the exhaustive global optimum for $K = 5$.}
\label{tab:qatar_results}
\begin{tabular}{lcccc}
\toprule
Method & Cost & Gap \% & Sens. & SMAC \\
\midrule
Random      & 8.21 & 29.7\% & 1.36 & 0.908 \\
Greedy-Sensitivity & 6.44 & 1.7\%  & 3.59 & 0.874 \\
Greedy-SMAC  & 6.80 & 7.4\%  & 2.13 & 0.816 \\
EFI-PCA     & 8.56 & 35.1\% & 1.89 & 0.976 \\
FDD+EFI     & 7.10 & 12.2\% & 2.72 & 0.884 \\
QUBO+SA & 6.33 & 0.0\% & 3.34 & 0.847 \\
Exhaustive  & 6.33 & 0.0\%  & 3.34 & 0.847 \\
\bottomrule
\end{tabular}
\end{table}

\begin{figure}[htbp]
    \centering
    \includegraphics[width=0.6\textwidth]{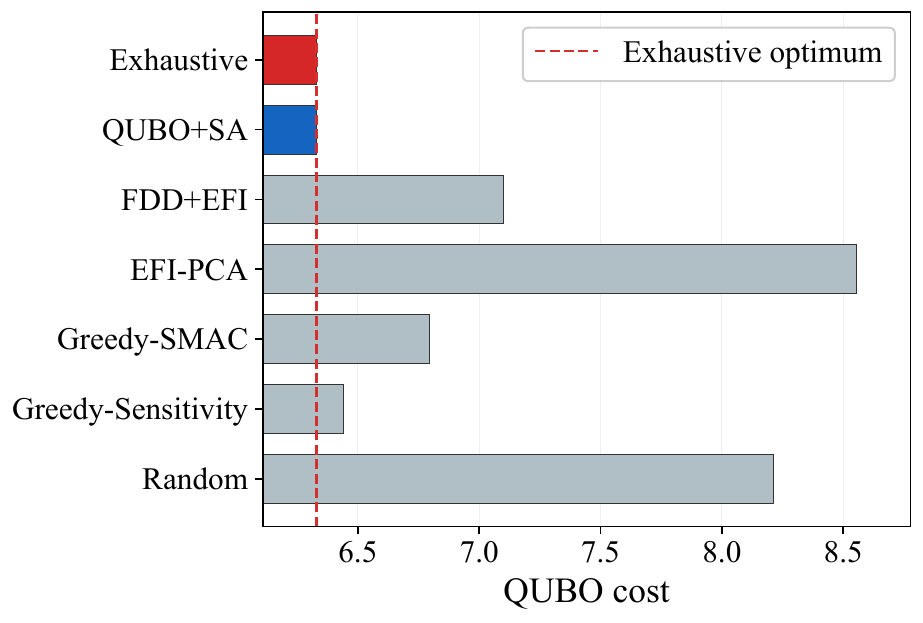}
    \caption{QUBO cost comparison for the Qatar Grandstand ($K=5$). }
    \label{fig:qatar_qubo_cost}
\end{figure}

\begin{figure}[htbp]
    \centering
    \includegraphics[width=0.6\textwidth]{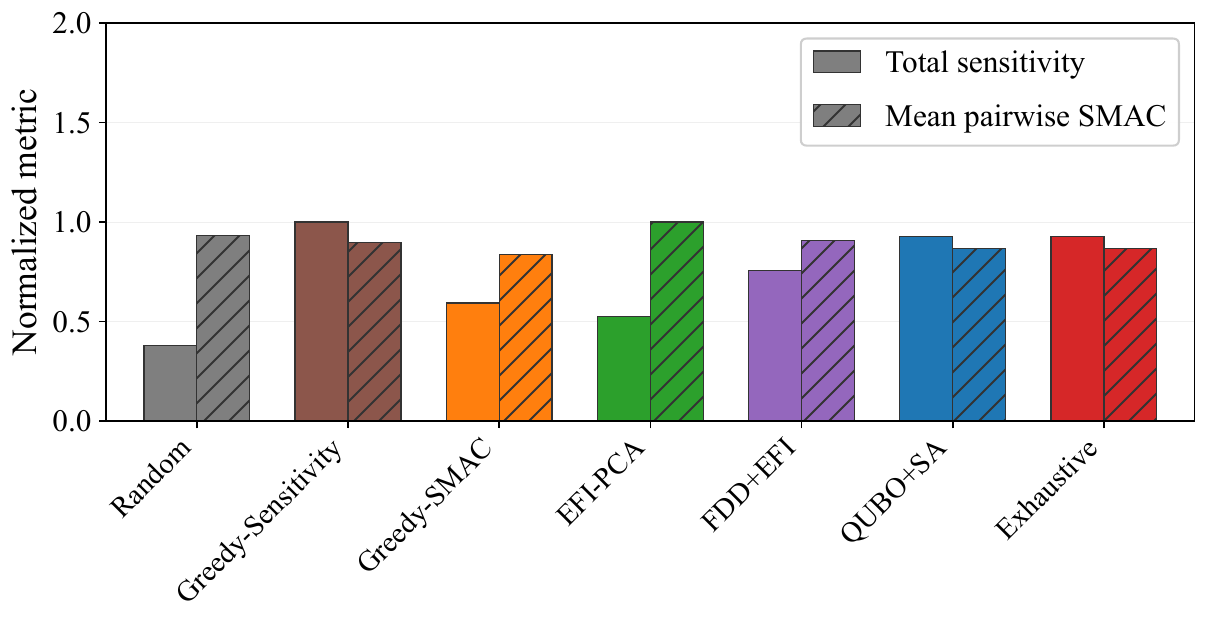}
    \caption{Normalised total sensitivity (solid) and mean SMAC redundancy (hatched) for the Qatar Grandstand ($K=5$). }
    \label{fig:qatar_method_comparison}
\end{figure}

Table~\ref{tab:qatar_results} summarises the performance of the six methods together with exhaustive enumeration ($\binom{30}{5} = 142{,}506$), which permits the exact global optimum to be available as a ground-truth reference. QUBO+SA matches the exhaustive optimum exactly, and this result is reproduced across all 50 independent SA trials with zero variance, indicating that the QUBO landscape constructed from raw field data is sufficiently well-conditioned for the heuristic to locate the best-known solution reliably. Figure~\ref{fig:qatar_qubo_cost} presents the QUBO cost comparison graphically. EFI-PCA is the worst performer among the six methods evaluated, as its PCA pseudo-modes provide the least reliable basis for the observability-driven selection on this compact, strongly correlated structure. FDD+EFI, which identifies mode shapes at the four well-separated resonance peaks of the grandstand, performs considerably better and surpasses the Random baseline, yet still trails the direct-spectral heuristics. Both outcomes are consistent with the compounding limitations of conventional OMA-based pipelines noted in Case Study~1, namely the propagation of estimation errors introduced during the intermediate mode-shape extraction step into the downstream EFI selection.

\begin{figure}[htbp]
    \centering
    \includegraphics[width=0.4\textwidth]{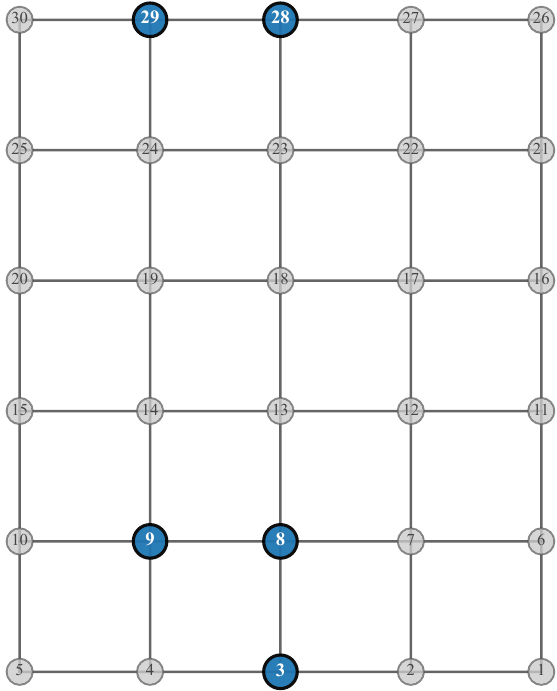}
    \caption{QUBO+SA sensor placement on the Qatar Grandstand measurement grid ($K=5$).}
    \label{fig:qatar_sensors_qubo}
\end{figure}

Decomposing the QUBO cost into its constituent terms reveals the sensitivity--redundancy trade-off at its most extreme on this dataset (Figure~\ref{fig:qatar_method_comparison}). The compact geometry and coherent ambient excitation produce pervasive spectral correlation across all 30 measurement locations. Under such conditions, Greedy-Sensitivity selects the most energetic sensors and achieves the highest raw sensitivity, but its mean SMAC remains only marginally below Random selection, indicating that the selected locations still carry largely redundant spectral content. Greedy-SMAC attains the lowest redundancy but at a substantial sensitivity cost. This single-objective trade-off, already apparent in Case Study~1, is amplified here by the correlation that characterises a compact grandstand geometry. QUBO+SA resolves this conflict by simultaneously optimising both objectives, achieving high sensitivity with the second-lowest redundancy among all methods. Unlike the preceding case studies, where distinct structural regions offered clear separation between informative and non-redundant locations, the QUGS favours a globally informed selection strategy to identify the high-quality sensor subsets. The resulting sensor layout is illustrated in Figure~\ref{fig:qatar_sensors_qubo}. Laterally, the placement concentrates on the two central columns, with adjacent sensor pairs in the top row and the second row from the bottom that capture local mode-shape variations at the most informative joints, supplemented by a single sensor in the bottom cantilever row. The exhaustive solution produces an identical layout, confirming exact recovery of the optimum by the heuristic solver.  

\section{Conclusions}
\label{sec:conclusions}

This paper has presented a novel model-free sensor placement framework in which the optimal sensor selection problem is formulated as a Quadratic Unconstrained Binary Optimisation that encodes spectral sensitivity and SMAC redundancy directly from measured vibration records. The resulting QUBO matrix is solved by classical Simulated Annealing with swap-based cardinality enforcement. Three case studies of increasing complexity have been used to validate the framework. The key conclusions are as follows:

\begin{itemize}

  \item \textbf{Joint sensitivity--redundancy encoding outperforms single-axis
        heuristics.} Single-objective heuristics each dominate one axis of the
        cost and degrade on the other. Greedy-Sensitivity maximises raw
        sensitivity at the price of high inter-sensor redundancy, while
        Greedy-SMAC minimises redundancy at the price of low sensitivity.
        QUBO+SA achieves a favourable balance of both axes,
        producing the lowest joint cost across three case studies considered and matching the
        certified exhaustive optimum on the two benchmarks where enumeration
        is feasible, a result reproduced across all 50 independent SA trials.
        The methodological contribution, therefore, lies in encoding the
        sensitivity--redundancy trade-off as a single quadratic cost function
        that the solver optimises collectively rather than sequentially.

 \item \textbf{The encoding is compatible with non-synchronous acquisition.} Both QUBO
        ingredients, the integrated Welch PSD and the normalised FFT
        magnitude spectra are computed independently per candidate
        location, so assembling $\bm{Q}$ does not require phase-synchronised
        multi-channel records or permanent reference sensors. The formulation
        is therefore compatible with roving sensor campaigns
        in which a limited instrument set is repositioned across the
        candidate pool. This is particularly useful for large-scale structures where the number of available sensors is constrained or where practical limitations related to site accessibility, cable length, or operational conditions hinder fully synchronous measurements.

  \item \textbf{Direct spectral objectives outperform OMA-based pipelines on the joint criterion.} EFI-PCA and FDD+EFI never match QUBO+SA on the QUBO cost across the three case studies. On the independent mass-weighted modal-observability log-determinant,  QUBO+SA performs strongly even though this D-optimality criterion is not included in its objective function, demonstrating that the resulting sensor layouts preserve a high degree of modal observability.

  \item \textbf{Model-free recovery on experimental data.} On the Qatar
        University Grandstand, the framework operated on
        experimental acceleration records from a laboratory-scale benchmark
        structure, with no finite-element model and no operational modal
        analysis, and matched the exhaustive optimum. This addresses the
        model-dependency bottleneck that limits classical EFI-type methods in
        deployments where a calibrated numerical model is unavailable or
        expensive to obtain.

\end{itemize}
The present framework assumes ambient excitation and a fixed healthy-state baseline. Environmental variability, such as temperature-induced stiffness changes, is not yet encoded in the QUBO formulation. Multi-condition robustness could be enhanced by aggregating the sensitivity and SMAC redundancy matrices computed from measurements acquired under diverse environmental and operational conditions. A further limitation concerns the redundancy metric itself. The SMAC is built from magnitude spectra, so it is an auto-spectral quantity and is blind to the relative sign and phase between channels. Two mirror-symmetric locations on a symmetric structure can therefore yield nearly identical magnitude spectra, and the same can happen at two locations observing a pair of closely spaced or repeated modes. The SMAC then treats such locations as redundant even when their signed responses are in fact complementary, and the approximation of Appendix~\ref{app:fft_mac} also loses accuracy in this regime. Recovering this distinction requires cross-spectral information, and therefore synchronous acquisition or a single permanent reference channel. The dominant modes in the three case studies considered here are sufficiently well-separated that this failure mode does not visibly degrade placement quality. A phase-aware, reference-linked variant of the redundancy criterion, validated on strongly symmetric or closely spaced systems, is an important direction for future work.

Beyond these methodological extensions, the framework also opens hardware and integration opportunities. The native compatibility of the QUBO formulation with quantum annealing hardware could be exploited to address candidate pools at scales where classical simulated annealing may become computationally prohibitive. Finally, the placement framework could be coupled with online damage detection algorithms to create adaptive monitoring systems whose sensor configurations evolve in response to changing structural conditions.

Overall, this research demonstrates that casting sensor placement as a QUBO problem with direct spectral objectives provides a unified, model-free framework that, on the three benchmarks studied, locates high-quality solutions across a range of problem scales, from small to large numerical benchmarks and on to a real experimental structure, offering a principled alternative to the greedy and model-dependent methods that currently dominate SHM practice.

\section*{Acknowledgements}

This work is supported by the Italian Ministry of University and Research (MUR) under the National Recovery and Resilience Plan (PNRR), Mission 4 ``Education and Research'', Component 2 ``From Research to Business'', Investment 1.2, through the funding scheme for projects presented by young researchers (project code SOE2024\_0000165, CUP J87G25000140007). García-Macías also acknowledges the financial support from the Spanish Ministry of Science, Innovation and Universities (MICIU), the State Research Agency (AEI), and the European Union under the project ``INTELligent preventive diagnostics for climate-resilient civil structures in coastal-maritime environments'' (INTEL-MAR) (Ref: PID2024-161211OA-I00). Filippo Ubertini acknowledges support from FABRE – “Research consortium for the evaluation and monitoring of bridges, viaducts and other structures” (\url{http://www.consorziofabre.it/en}). Any opinion expressed in the paper does not necessarily reflect the view of the funders. The authors also thank the Qatar University team for making the benchmark dataset publicly available at \url{https://onur-avci.com/benchmark/}.

\section*{CRediT authorship contribution statement}

\textbf{Pranjal Tamuly:} Conceptualization, Methodology, Software, Validation, Formal analysis, Investigation, Data curation, Visualization, Writing~-- original draft, Writing~-- review \& editing. \textbf{Enrique Garc\'{i}a Mac\'{i}as:} Supervision, Investigation, Writing~-- original draft, Writing~-- review \& editing. \textbf{Filippo Ubertini:} Supervision, Writing~-- original draft, Writing~-- review \& editing. \textbf{Stefano Ubertini:} Supervision, Writing~-- original draft, Writing~-- review \& editing.

\section{Declaration of competing interest}

There are no relevant financial or non-financial competing interests to report.

\section{Data Availability Statement}
Data and codes are available upon request.

\appendix
\section{Relationship of the SMAC to the Classical Mode-Shape MAC}
\begin{proposition}\label{prop:fft_mac}
\normalfont
Under broadband ambient excitation with well-separated modes, the
SMAC defined in \Cref{eq:mac_matrix} approximates a MAC computed from
energy-weighted absolute mode-shape amplitudes:
\begin{equation}
  R_{ij}
  = \bigl(\hat{\bm{Y}}_i \cdot \hat{\bm{Y}}_j\bigr)^{2}
  \;\approx\;
  \frac{\bigl(\sum_r |\phi_{ir}|\,|\phi_{jr}|\,E_r\bigr)^{2}}
       {\bigl(\sum_r |\phi_{ir}|^{2}\,E_r\bigr)
        \bigl(\sum_r |\phi_{jr}|^{2}\,E_r\bigr)},
  \label{eq:prop_mac}
\end{equation}
where $\phi_{ir}$ is the $r$-th mode-shape component at location~$i$
and $E_r=\sum_{f_k\in\mathcal{B}_r}|H_r(f_k)|^{2}\,|F_r(f_k)|^{2}$
accumulates the vibration energy of mode~$r$ over its resonance
neighbourhood~$\mathcal{B}_r$.  For uniform weights the expression
reduces to a MAC computed from absolute mode-shape amplitudes, which
constitutes an upper bound on the classical signed mode-shape MAC
and provides a conservative redundancy estimate.
\end{proposition}

\label{app:fft_mac}

\begin{proof}
The SMAC is evaluated on the record-averaged magnitude spectrum
$\bar{\bm{Y}}_i = \tfrac{1}{N}\sum_s \bigl|A_i^{(s)}\bigr|$.  Under broadband
ambient excitation, the frequency-domain acceleration at location~$i$ follows
from modal superposition over $n_{\mathrm{m}}$ retained modes (the record
index is suppressed for brevity):
\begin{equation}
  A_i(f) = \sum_{r=1}^{n_{\mathrm{m}}} \phi_{ir}\, H_r(f)\, F_r(f),
  \label{eq:app_frf}
\end{equation}
where $\phi_{ir}$ is the $r$-th mode-shape component at location~$i$,
$H_r(f)$ is the frequency response function of mode~$r$, and $F_r(f)$ is the modal forcing spectrum.  When
the modes are well separated, the response magnitude at each resonance
$f\approx f_r$ is dominated by a single mode:
\begin{equation}
  |A_i(f_r)| \;\approx\; |\phi_{ir}|\,|H_r(f_r)|\,|F_r(f_r)|.
  \label{eq:app_mag}
\end{equation}
The unnormalised dot product of the FFT magnitude spectra at
locations~$i$ and~$j$ sums over all $N_f$ frequency bins.  Partitioning
the frequency axis into non-overlapping neighbourhoods
$\mathcal{B}_r$ of each resonance and noting that the bins outside
these neighbourhoods contribute negligibly to give
\begin{equation}
  \bar{\bm{Y}}_i \cdot \bar{\bm{Y}}_j
  = \sum_{k=1}^{N_f} \bar{Y}_i(f_k)\,\bar{Y}_j(f_k)
  \;\approx\; \sum_{r=1}^{n_{\mathrm{m}}}
    |\phi_{ir}|\,|\phi_{jr}|\,
    \underbrace{\sum_{f_k\in\mathcal{B}_r}
      |H_r(f_k)|^{2}\,|F_r(f_k)|^{2}}_{\displaystyle\triangleq\; E_r}.
  \label{eq:app_dot}
\end{equation}
Similarly,
$\|\bar{\bm{Y}}_i\|_2^{2} \approx \sum_r |\phi_{ir}|^{2}\,E_r$, with the energy
weight $E_r$ now formed from the record-averaged magnitudes.
Dividing by the norms to form the unit-normalised dot product and
squaring yields
\begin{equation}
  \bigl(\hat{\bm{Y}}_i \cdot \hat{\bm{Y}}_j\bigr)^{2}
  \;\approx\;
  \frac{\bigl(\sum_r |\phi_{ir}|\,|\phi_{jr}|\,E_r\bigr)^{2}}
       {\bigl(\sum_r |\phi_{ir}|^{2}\,E_r\bigr)
        \bigl(\sum_r |\phi_{jr}|^{2}\,E_r\bigr)},
\end{equation}
which is \Cref{eq:prop_mac}.  Because the FFT magnitude discards sign
information, the numerator uses $|\phi_{ir}||\phi_{jr}|$ in place of
the signed product $\phi_{ir}\phi_{jr}$.  By the triangle inequality
$\sum_r|\phi_{ir}||\phi_{jr}| \geq |\sum_r\phi_{ir}\phi_{jr}|$, so
for uniform weights the SMAC constitutes an upper bound on the
classical signed mode-shape MAC; this makes the redundancy criterion
conservative, penalising co-selection at least as strongly as the
classical MAC would.  The energy weighting is in fact
beneficial: modes with high vibration energy, those the deployed
network will observe in practice, receive greater weight, while
poorly excited or heavily damped modes contribute less.  When two or
more modes share a frequency neighbourhood $\mathcal{B}_r$ the
single-mode approximation in \Cref{eq:app_mag} degrades.  Finally, because the
averaging is performed on the magnitude spectra \emph{before} the cosine, each
$\bar{\bm{Y}}_i$ is a per-channel, realisation-independent quantity; the
resulting $R_{ij}$ therefore depends only on the auto-spectra of channels $i$
and $j$ and is invariant to the relative timing of their acquisition, so it is
identical for synchronous and asynchronous (roving) measurements.
\end{proof}

\section{Derivation of the SMAC from Normalised Spectra}
\label{app:mac_derivation}

This appendix derives \Cref{eq:mac_matrix} from the
unit-normalised FFT spectra defined in \Cref{eq:fft_norm}.

\begin{proof}
The classical Modal Assurance Criterion between two arbitrary real
vectors $\bm{u},\bm{v}\in\mathbb{R}^{N_f}$ is defined
as~\cite{allemang2003}
\begin{equation}
  \mathrm{MAC}(\bm{u},\bm{v})
  = \frac{(\bm{u}^{\top}\bm{v})^{2}}
         {(\bm{u}^{\top}\bm{u})\,
          (\bm{v}^{\top}\bm{v})}.
  \label{eq:app_mac_general}
\end{equation}
Substituting the unit-normalised averaged spectra
$\hat{\bm{Y}}_i
 = \bar{\bm{Y}}_i/\|\bar{\bm{Y}}_i\|_2$ from
\Cref{eq:fft_norm} into \Cref{eq:app_mac_general} gives
\begin{equation}
  R_{ij} \;\triangleq\; \mathrm{MAC}\!\bigl(\hat{\bm{Y}}_i,\,
                       \hat{\bm{Y}}_j\bigr)
  = \frac{\bigl(\hat{\bm{Y}}_i^{\top}
                 \hat{\bm{Y}}_j\bigr)^{2}}
         {\underbrace{\hat{\bm{Y}}_i^{\top}
                      \hat{\bm{Y}}_i}_{=\,1}\;\;
          \underbrace{\hat{\bm{Y}}_j^{\top}
                      \hat{\bm{Y}}_j}_{=\,1}}
  = \bigl(\hat{\bm{Y}}_i \cdot
          \hat{\bm{Y}}_j\bigr)^{2},
  \label{eq:app_mac_unit}
\end{equation}
where the denominator reduces to unity because both vectors have unit
Euclidean norm by construction.  The result lies in $[0,1]$ by the
Cauchy--Schwarz inequality, which establishes \Cref{eq:mac_matrix}.

Because the averaged FFT magnitude vectors are real and non-negative
($\bar{\bm{Y}}_i \geq \bm{0}$ entry-wise), the dot product
$\hat{\bm{Y}}_i \cdot \hat{\bm{Y}}_j \geq 0$ always, so squaring introduces no
sign ambiguity.  By commutativity of the dot product $R_{ij}=R_{ji}$, and
$R_{ii} = (\hat{\bm{Y}}_i \cdot \hat{\bm{Y}}_i)^{2} = 1$, so the matrix
$\bm{R}\in[0,1]^{M\times M}$ is symmetric with unit diagonal, which
establishes \Cref{eq:mac_matrix}.  The averaging over the $N$ records is
performed on the magnitude spectra in \Cref{eq:fft_band}, that is, before the
cosine; this both stabilises the estimate against record-level excitation
variability and makes $R_{ij}$ a function of the per-channel averaged spectra
alone, hence independent of the relative timing of the channels' acquisition.
\end{proof}

\section{Derivation of the QUBO Matrix Entries}
\label{app:qubo_derivation}

This appendix derives \Cref{eq:Q_diag,eq:Q_offdiag} by matching
the cost function $H(\bm{x})$ in \Cref{eq:hamiltonian} to the
standard QUBO quadratic form.

\begin{proof}
The QUBO form requires
$H(\bm{x})=\bm{x}^{\!\top}\bm{Q}\bm{x}$ for a symmetric matrix
$\bm{Q}\in\mathbb{R}^{M\times M}$.  Expanding the quadratic form:
\begin{equation}
  \bm{x}^{\!\top}\bm{Q}\bm{x}
  = \sum_{i=1}^{M}\sum_{j=1}^{M} Q_{ij}\,x_i x_j
  = \sum_{i=1}^{M} Q_{ii}\,x_i^{2}
  + \sum_{\substack{i,j=1\\i\neq j}}^{M} Q_{ij}\,x_i x_j.
  \label{eq:app_expand}
\end{equation}
For binary variables $x_i\in\{0,1\}$ the identity $x_i^{2}=x_i$
holds, so the diagonal sum becomes linear.  The off-diagonal double
sum counts each unordered pair $\{i,j\}$ twice (once as $(i,j)$ and
once as $(j,i)$); since $Q_{ij}=Q_{ji}$ and $x_ix_j=x_jx_i$, these
two contributions are identical, giving
\begin{equation}
  \bm{x}^{\!\top}\bm{Q}\bm{x}
  = \sum_{i=1}^{M} Q_{ii}\,x_i
  + 2\sum_{i<j} Q_{ij}\,x_i x_j.
  \label{eq:app_canonical}
\end{equation}
Equating \Cref{eq:app_canonical} with \Cref{eq:hamiltonian}
term by term:
\begin{equation}
  \underbrace{\sum_{i} Q_{ii}\,x_i}_{\text{linear}}
  + \underbrace{2\sum_{i<j} Q_{ij}\,x_i x_j}_{\text{quadratic}}
  \;=\;
  \underbrace{-\alpha\sum_{i} I_i\,x_i}_{\text{linear}}
  + \underbrace{\beta\sum_{i<j} R_{ij}\,x_i x_j}_{\text{quadratic}}.
  \label{eq:app_match}
\end{equation}
Since the monomials $\{x_i\}$ and $\{x_ix_j\}_{i<j}$ are linearly
independent over $\{0,1\}^M$, their coefficients must match
individually:
\begin{alignat}{3}
  &\text{Linear:}    &\quad Q_{ii} &= -\alpha\,I_i,
    &\qquad &\forall\; i, \label{eq:app_Qdiag}\\[4pt]
  &\text{Quadratic:} &\quad 2\,Q_{ij} &= \beta\,R_{ij}
    \;\;\Longrightarrow\;\; Q_{ij} = \tfrac{1}{2}\,\beta\,R_{ij},
    &\qquad &\forall\; i<j. \label{eq:app_Qoff}
\end{alignat}
Setting $Q_{ji}=Q_{ij}$ by symmetry completes the matrix.  The factor
$\tfrac{1}{2}$ in \Cref{eq:app_Qoff} compensates for the double
counting inherent in the symmetric quadratic form: each physical pair
$\{i,j\}$ contributes $Q_{ij}x_ix_j + Q_{ji}x_jx_i = 2Q_{ij}x_ix_j$
to $\bm{x}^{\!\top}\bm{Q}\bm{x}$, so storing half the intended
penalty in each of $Q_{ij}$ and $Q_{ji}$ recovers the full penalty
$\beta R_{ij}$ exactly.

As verification, substituting
\Cref{eq:app_Qdiag,eq:app_Qoff} back into
\Cref{eq:app_canonical}:
\begin{align}
  \bm{x}^{\!\top}\bm{Q}\bm{x}
  &= \sum_{i}(-\alpha I_i)\,x_i
   + 2\sum_{i<j}\tfrac{1}{2}\beta R_{ij}\,x_ix_j \notag\\
  &= -\alpha\sum_{i}I_i\,x_i
   + \beta\sum_{i<j}R_{ij}\,x_ix_j
  = H(\bm{x}).
  \label{eq:app_verify}\qedhere
\end{align}
\end{proof}

\clearpage
\bibliographystyle{elsarticle-num}
\bibliography{references}

\end{document}